\documentclass[aip,jcp,reprint,amsmath,amssymb,floatfix,citeautoscript,nofootinbib]{revtex4-2}
\usepackage{cancel}
\usepackage{mathtools}
\usepackage{physics}
\usepackage{graphicx}
\usepackage{amsthm}
\usepackage{bm}
\usepackage{dcolumn}
\usepackage{longtable}
\usepackage{ragged2e}
\usepackage{newtxtext,newtxmath}
\usepackage[version=3]{mhchem} 
\usepackage[T1]{fontenc}
\usepackage[colorlinks=true,allcolors=blue]{hyperref}
\usepackage[capitalise]{cleveref}
\usepackage{mhchem}
\usepackage[dvipsnames]{xcolor}
\usepackage{cancel}
\usepackage{siunitx} 

\newcommand{\vk}{\mathbf{k}}
\newcommand{\kv}{\mathbf{k}}

\newcommand{\iu}{\mathrm{i}}

\newcommand{\boltz}{k_\mathrm{B}}
\newcommand{\TC}{$T_\mathrm{C}$}

\allowdisplaybreaks

\begin{document}

\title{Holstein--Primakoff Dynamical Embedding for Finite-Temperature Response of Magnetic Quantum Materials}

\author{Ming Wen}
\affiliation{Department of Chemistry and Biochemistry, The Ohio State University, Columbus, OH 43210, USA}

\author{Sohang Kundu}
\email{kundu.78@osu.edu}
\affiliation{Department of Chemistry and Biochemistry, The Ohio State University, Columbus, OH 43210, USA}

\begin{abstract}
Simulating the quantum dynamics of interacting magnons in periodic magnetic materials poses a formidable many-body challenge, particularly at finite temperatures and in systems with complex magnetic architectures. 
Here, we present Holstein--Primakoff dynamical mean-field theory (HP-DMFT), a scalable quantum embedding framework that exploits the spatial locality of magnon--magnon correlations to dramatically reduce the computational cost of capturing finite-temperature spin dynamics beyond linear spin-wave theory. We demonstrate rapid and systematic convergence of magnon spectra with fragment sizes in two-dimensional ferromagnets over a broad range of temperatures. Remarkably, for monolayer CrBr$_3$, we show that HP-DMFT quantitatively reproduces magnon energy shifts and linewidths measured in recent inelastic neutron scattering experiments at a negligible fraction of the computational cost of competing lattice-wide many-body treatments. 
Our calculations further capture the anisotropy-induced crossover from quadratic to near-cubic temperature dependence of magnon energy shifts at low temperatures, a feature that has eluded previous numerical studies. These results establish HP-DMFT as a powerful many-body platform for predictive simulations of spin dynamics in complex magnetic materials.
\end{abstract}

\maketitle

\vspace{0.5em}

\section{Introduction}

The concept of spin waves was introduced by Bloch in 1930 to explain the reduction in spontaneous magnetization of ferromagnets at finite temperatures.~\cite{Bloch1930} 
Magnons, the quantized excitations of spin waves have since become central to the understanding of collective spin dynamics~\cite{kitagawaSqueezedSpinStates1993,liCollectiveSpinLightLightMediated2022,ainsworthAnalyticalTheoryHigherOrder2026} and the interplay of spins with electronic and lattice degrees of freedom.~\cite{bozhkoMagnonphononInteractionsMagnon2020,liAdvancesCoherentCoupling2021,wangMagnonPhononCoupling2023}
Interest in magnons has been reinvigorated by recent advances in spintronics and magnonics, with promising applications in next-generation computing technologies~\cite{Chumak2015,Baltz2018,Chumak2022,LachanceQuirion2019,Khitun2025,Balinskyy2024,Song2025}.

\begin{figure*}
    \centering
    \includegraphics[width=0.9\linewidth]{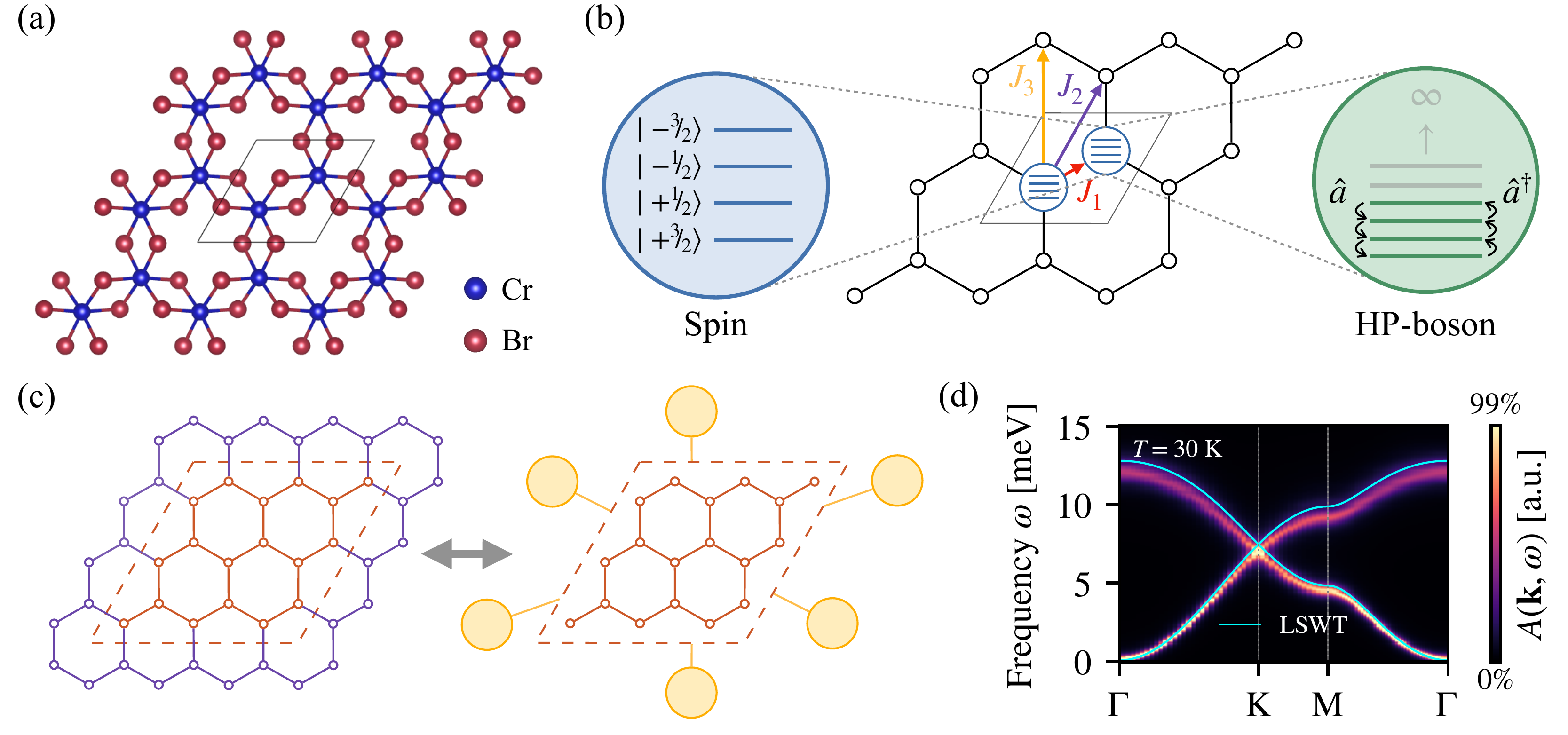}
    \caption{
    Overview of the Holstein--Primakoff dynamical mean-field theory.
    (a) The 2D monolayer CrBr$_3$ honeycomb lattice presented as an example $3 \times 3$ fragment.
    Primitive unit cell is marked in the center.
    (b) Heisenberg model illustration of CrBr$_3$ lattice (Br atoms omitted). 
    The exchange interaction provided by three shells of Cr neighbors are represented by parameters $J_1$, $J_2$, and $J_3$. 
    Holstein--Primakoff transformation from the four spin states of an $S=3/2$ Cr ion  (blue circle on the left) onto bosonic occupation states with $n=0,1,2,3$ (green circle on the right).
    (c) Mapping of a periodic lattice (left) onto an impurity problem (right) comprising an interacting fragment (red box) coupled to a set of non-interacting magnon bath modes (yellow orbs), representing the surrounding lattice (purple) as environment.
    (d) Magnon spectral function of CrBr$_3$ calculated by HP-DMFT with fragment size $6 \times 6$ at 30~K. Zero-temperature LSWT reference is marked with cyan solid curves.}
    \label{fig: overview}
\end{figure*}

A standard microscopic description of magnons in magnetically ordered materials begins with the Holstein--Primakoff (HP) transformation which maps spin operators onto bosonic creation and annihilation operators, followed by a large-$S$ expansion about a classical magnetic reference, as illustrated in Fig~\ref{fig: overview}(b).~\cite{Holstein1940,Oguchi1960,Auerbach1994}
Truncating the HP-expansion at the quadratic level yields linear spin-wave theory (LSWT),~\cite{dysonGeneralTheorySpinWave1956,Toth2015} in which magnons emerge as non-interacting quasiparticles. 
While LSWT provides a useful starting point for interpreting magnetic excitations, it neglects magnon--magnon interactions.~\cite{Manousakis1991,Toth2015,Zhitomirsky2013}
Owing to low excitation energies, magnons acquire substantial thermal occupations at relatively low temperatures, such that magnon--magnon scattering significantly renormalizes magnon energies, producing finite linewidths, lifetimes, and multi-magnon spectral weights.~\cite{Oguchi1960,Zhitomirsky2013,Fleury1968,Pal2023,Elnaggar2023} 
Beyond purely thermal effects, magnon--magnon interactions are also pronounced in frustrated and noncollinear magnets where quantum fluctuations dominate spin response,~\cite{Zhitomirsky2013,Winter2017}
and are expected to provide nonlinearities for coherent manipulation of spin states in quantum magnonic devices.~\cite{Khitun2025, Yuan2022, Serha2026}

A quantitative description of interacting magnons in periodic magnetic materials presents a challenging many-body problem. 
Conventional perturbative treatments of the HP-expanded Hamiltonian (hereafter referred to as HP-PT) can be computationally demanding, limiting their applicability to materials with complex magnetic structures.~\cite{Oguchi1960,igarashi1ExpansionThermodynamic1992,liSelfconsistentRenormalizedSpinwave2026a,etoFateTopologicalDirac2026} 
Moreover, HP-PT becomes increasingly unreliable in regimes of strong magnon--magnon interactions \cite{Zhitomirsky2013}. 
Dynamical mean-field theory (DMFT) offers an attractive paradigm for addressing such challenges, as demonstrated by its success in describing correlated electronic materials,~\cite{Georges1996,zgidDynamicalMeanfieldTheory2011,chibaniSelfconsistentGreensFunction2016,zhuEfficientFormulationInitio2020} and more recently anharmonic lattice dynamics.~\cite{shihAnharmonicLatticeDynamics2022,jasrasariaStrongAnharmonicityDictates2025,kundu2026aivdmft} 
An appealing feature of these formulations is that non-interacting dynamics of the periodic lattice can be treated exactly, while many-body correlations are included through a self-consistently defined impurity problem. Existing extensions of DMFT to quantum spin systems, nevertheless, formulate the embedding problem directly in the spin representation, or via stochastic spin fields,~\cite{Otsuki2013,Grassser2021,bieniekDynamicalMeanfieldTheory2026} where an analogous definition of the non-interacting periodic lattice problem is not readily available. Thus, capturing the collective nature and symmetry of magnon modes can itself pose challenges limited by fragment sizes.~\cite{Otsuki2013} 
Further, increasing fragment size in the spin representation leads to an exponentially growing fragment Hilbert space. 

Here, we introduce the Holstein--Primakoff dynamical mean-field theory (HP-DMFT), a quasiparticle-based embedding framework for quantum dynamics of interacting magnons in extended magnetic materials. 
By exploiting the natural partitioning of the HP-expanded Hamiltonian, HP-DMFT treats collective magnon propagation exactly at the LSWT level throughout the periodic lattice, while incorporating magnon--magnon correlations within the self-consistently defined impurity problem. 
This formulation also allows for controllable growth of the fragment Hilbert space when describing correlations beyond LSWT.

In this work, we formulate and demonstrate HP-DMFT for two-dimensional ferromagnets, focusing on the temperature dependence of magnon energies and lifetimes. 
As for realistic material application, we investigate CrBr$_3$, a layered honeycomb magnet with ferromagnetic intralayer ordering. 
HP-DMFT reproduces the temperature-dependent magnon dispersions and lifetimes of CrBr$_3$ measured by inelastic neutron scattering (INS) experiments over a temperature range of 10~K to 40~K at a fraction of the computational cost of competing theoretical approaches. 
Notably, HP-DMFT captures the low-temperature crossover from quadratic to approximately cubic temperature dependence of magnon energy shifts and linewidths, a feature that has eluded previous numerical studies. 
These results establish HP-DMFT as a computationally efficient yet accurate framework for simulating interacting magnon dynamics in realistic quantum materials. 

\section{Theory}
We begin with the spin Hamiltonian
\begin{equation}
\label{eq: Heis Hamil}
\begin{split}
H= &- \sum_n \sum_{\langle ij\rangle_n}J_n (\mathbf{S}_i\cdot\mathbf{S}_j)
+ \sum_n\sum_{\langle ij\rangle_n}\mathbf{D}_{n,ij}\cdot (\mathbf{S}_i\times\mathbf{S}_j) \\
&- A\sum_i{\mathbf{S}^z_i}^2 - B\sum_{i}{\mathbf{S}^z_i}.
\end{split}
\end{equation}
Here, $J_n$ and $\mathbf{D}_{n,ij}$ denote isotropic exchange and Dzyaloshinski-Moriya (DMI) interactions~\cite{dzyaloshinskyThermodynamicTheoryWeak1958,moriyaAnisotropicSuperexchangeInteraction1960} respectively between $n$-th nearest neighbor spin sites, while $A$ is the single-ion anisotropy and $B$ is an applied external magnetic field along the $z$-axis. 
Magnetic anisotropy is essential for stabilizing spontaneous magnetic order in low dimensions, as dictated by the Mermin--Wagner theorem.\cite{merminAbsenceFerromagnetismAntiferromagnetism1966} 
In this work, we set $\mathbf{D}_{n,ij}=0$, consistent with 
the negligible DMI reported previously for CrBr$_3$.~\cite{nikitinThermalEvolutionDirac2022} 
% \sk{Paper in prep} 
The interplay between spin--spin exchange and DMI is the focus of our separate study comparing Cr$X_3$ ($X=$ Br, I) and Cr$Y$Te$_3$ ($Y=$ Si, Ge).~
\cite{chenMagneticFieldEffect2021,wen2026dmi} 
We also neglect long-range magnetic dipole--dipole interactions,~\cite{wangMagneticDipoledipoleInteraction2018, solovyevLongrangeMagneticInteraction2026, kiemCrucialRoleMagnetic2026} which can become important in the long-wavelength limit, and focus instead on the exchange-dominated magnon regime probed by INS experiments,~\cite{maMagnetoelasticCouplingStrongly2025} where magnon lifetimes are on the order of picoseconds to nanoseconds.~\cite{bayrakciLifetimesAntiferromagneticMagnons2013, lothMeasurementFastElectron2010} 

% and even microseconds.~\cite{serhaUltralonglivingMagnonsQuantum2026}

INS probes the dynamical spin structure factor, related
to the spin susceptibility~\cite{Zhitomirsky2013, Bai2023} $\chi$ through the
fluctuation--dissipation theorem.~\cite{vanhoveTimeDependentCorrelationsSpins1954,kuboFluctuationdissipationTheorem1966} For collinear
ferromagnets, magnon excitations are captured specifically as
the transverse spin susceptibility
\begin{equation}
\label{eq:spin_corr}
\chi_{ij}^{\pm}(t) = -i\theta(t)
\left\langle
[\hat{S}_i^+(t),\hat{S}_j^-(0)]
\right\rangle,
\end{equation}
where $\hat{S}_i^\pm=\hat{S}_i^x\pm i\hat{S}_i^y$,
$\theta(t)$ is the Heaviside step function, and angular
brackets denote a thermal average. A natural starting point for describing this response is provided by the
Holstein--Primakoff transformation.

\subsection{Holstein-Primakoff Expansion}
For a chosen magnetic reference, we can define a local Cartesian frame at each site where all ordered moments point along $+z$.
The HP representation is then written as
\begin{equation}
\begin{aligned}
\hat S_i^z &= S-\hat n_i,\\
\hat S_i^+ &= \sqrt{2S-\hat n_i}\,\hat a_i,\\
\hat S_i^- &= \hat a_i^\dagger\sqrt{2S-\hat n_i},
\end{aligned}
\label{eq:hp_transform}
\end{equation}
where $\hat n_i=\hat a_i^\dagger\hat a_i$.
Unlike ordinary bosons, occupations of the HP-bosons are restricted as $0 \leq n_i \leq 2S$, by the square-root $\sqrt{2S-\hat n_i}$,~\cite{Liu2026} as depicted in Fig.~\ref{fig: overview}(b).

In the low-excitation regime, $\langle \hat n_i\rangle/(2S)\ll 1$, the square root can be expanded as
\begin{equation}
\begin{aligned}
\sqrt{2S-\hat n_i}
&=\sqrt{2S}\left(1-\frac{\hat n_i}{2S}\right)^{1/2}\\
&=\sqrt{2S}\left[1-\frac{\hat n_i}{4S}
-\frac{\hat n_i^2}{32S^2}+O\left(\frac{\hat n_i^3}{S^3}\right)\right].
\label{eq:sqrt}
\end{aligned}
\end{equation}
Substituting the expansion into the spin Hamiltonian of Eqn.~\eqref{eq: Heis Hamil}, and normal ordering the resulting operator terms, we get
\begin{equation}
H=H^{(0)}+H^{(1)}+H^{(2)}+H^{(3)}+H^{(4)}+\cdots .
\label{eq:HP expansion}
\end{equation}
Here $H_0$ is the classical reference energy and $H^{(p)}$ contains terms with $p$ bosonic creation or annihilation operators. 
For the collinear magnets considered in this work, setting $\mathbf{D}_{n,j}=0$ ensures that rotational symmetry about the ordered reference preserves the total boson number, such that all odd-order terms in Eqn.~\eqref{eq:HP expansion} vanish\cite{verbaHamiltonianFormalismNonlinear2019}. 

Retaining terms up to quadratic  yields LSWT,
\begin{equation}
H^\mathrm{LSWT} = H^{(0)} + H^{(2)} ,
\end{equation}
whose normal modes represent non-interacting magnons. Within LSWT, HP-bosons behave as ordinary bosons, with the dilute occupation constraint $0\leq n_i\leq 2S$ no longer enforced. 
The remaining even-order terms in the HP-expansion, which provide a natural hierarchy of magnon--magnon interactions, account for corrections beyond LSWT.

For the exchange interaction, the leading contributions to $H^{(2)}$, 
$H^{(4)}$, and $H^{(6)}$ scale as $S$, $S^0$, and $S^{-1}$, 
respectively, with normal ordering generating additional 
contributions to $H^{(4)}$ at order $S^{-1}$.
In this work, we retain all contributions up to the absolute 
order $S^{-1}$,~\cite{liSelfconsistentRenormalizedSpinwave2026a} such that the exchange interaction between 
sites $i$ and $j$ can be expressed as
\begin{equation}
\mathbf{S}_i\cdot\mathbf{S}_j
\approx S^2+F^{(2)}_{ij}+F^{(4)}_{ij}+F^{(6)}_{ij},
\end{equation}
where the auxiliary operators $F^{(n)}_{ij}$ are defined as
\begin{equation}
\label{eq: F_operators}
\begin{aligned}
F^{(2)}_{ij}
&=S\left(
\hat a_i^\dagger\hat a_j+
\hat a_j^\dagger\hat a_i-
\hat n_i-\hat n_j
\right),\\
F^{(4)}_{ij}
&=\hat n_i\hat n_j
-\left(\frac{1}{4}+\frac{1}{32S}\right)
\left[
\hat a_i^\dagger(\hat n_i+\hat n_j)\hat a_j
+\mathrm{h.c.}
\right],\\
F^{(6)}_{ij}
&=\frac{1}{32S}
\left[
\hat a_i^\dagger
\left(
2\hat n_i\hat n_j
-\hat n_i(\hat n_i-1)
-\hat n_j(\hat n_j-1)
\right)
\hat a_j
+\mathrm{h.c.}
\right].
\end{aligned}
\end{equation}
A detailed derivation of $F^{(n)}_{ij}$ is provided in the Supporting Information. 
The single-ion anisotropy and Zeeman terms yield purely local quadratic 
and quartic contributions, given by
\begin{align}
H^{(2),\mathrm{aniso}}_i
&=(2AS-A+B)\hat n_i,\\
H^{(4),\mathrm{aniso}}_i
&=-A\hat n_i(\hat n_i-1).
\end{align}
Combining all terms through order $S^{-1}$ we get,
\begin{equation}
\label{eq: total Hamil}
H\approx H^{(0)}+H^{(2)}+H^{(4)}+H^{(6)},
\end{equation}
where
\begin{equation}
H^{(p)}=
-\sum_n J_n\sum_{\langle ij\rangle_n}F^{(p)}_{ij}
+\sum_i H^{(p),\mathrm{aniso}}_i,
\end{equation}
for $p\in\{2,4,6\}$, and $H^{(6),\mathrm{aniso}}_i=0$.

The HP expansion thus provides an explicit separation
into non-interacting and interacting terms,
\begin{equation}
H\approx\underbrace{H^{(0)}+H^{(2)}}_{H^{\rm LSWT}}
+\underbrace{H^{(4)}+H^{(6)}}_{H^{\rm int}}.
\label{eq:HP-DMFT setup}
\end{equation}
To leading order in the HP expansion, the transverse spin
susceptibility in Eqn.~\eqref{eq:spin_corr} reduces to
$\chi_{ij}^{\pm}(t)\approx 2S G_{ij}(t)$, where
\begin{equation}
\label{eq:magnon_gf}
G_{ij}(t)=-i\theta(t)\left\langle
[\hat{a}_i(t),\hat{a}_j^\dagger(0)]
\right\rangle
\end{equation}
is the retarded single-particle magnon Green's function,
the central quantity of interest in this work.~\cite{bruusManyBodyQuantumTheory2004}
The partitioning of the HP Hamiltonian in Eqn.~\eqref{eq:HP-DMFT setup} motivates the DMFT formulation to solve for $G_{ij}(\omega)$ [Fourier transformation of $G_{ij}(t)$], as developed below.

\subsection{Holstein-Primakoff Dynamical Mean Field Theory}

The partitioning in Eqn.~\eqref{eq:HP-DMFT setup} allows us to 
describe the propagation of non-interacting magnons throughout the periodic lattice while treating magnon--magnon correlations explicitly within a spatially embedded fragment. 
To this end, we formulate HP-DMFT by mapping the interacting lattice Hamiltonian onto an auxiliary impurity problem comprising a correlated magnetic fragment coupled to a bath of non-interacting magnon modes, where the coupling is determined self-consistently. 
For a comprehensive derivation of the general structure of DMFT, we refer to reviews in the literature.~\cite{Georges1996,zgidDynamicalMeanfieldTheory2011,chibaniSelfconsistentGreensFunction2016,zhuEfficientFormulationInitio2020,shihAnharmonicLatticeDynamics2022,jasrasariaStrongAnharmonicityDictates2025} 

We first partition the entire periodic lattice into identical supercells, each defining a fragment of the magnetic lattice.
The cellular Green's function is obtained by projecting and averaging the lattice Green's function onto a single fragment,
\begin{equation}
\label{eq: lattice GF}
\begin{aligned}
G^{\mathrm{cell}}(\omega)
&=\frac{1}{N_\kv}\sum_\kv G^{\mathrm{lat}}(\kv,\omega)\\
&=\frac{1}{N_\kv}\sum_\kv
\left[
(\omega+\iu\eta)I-H^{\mathrm{LSWT}}(\kv)
-\Sigma^{\mathrm{lat}}(\kv,\omega)
\right]^{-1},
\end{aligned}
\end{equation}
where $H^{\mathrm{LSWT}}(\kv)$ is the LSWT Hamiltonian in the supercell representation. The central approximation of cellular DMFT is to neglect inter-fragment differences in the lattice self-energy,
\begin{equation}
\label{eq: self-energy approx}
\Sigma^{\mathrm{lat}}(\kv,\omega)
\approx \Sigma^{\mathrm{imp}}(\omega),
\end{equation}
while retaining its full frequency dependence and spatial 
structure within the fragment. Increasing the fragment size thus systematically extends the range of magnon--magnon correlations incorporated until convergence is reached.

The  coupling of the fragment to the surrounding 
lattice is encoded in a frequency-dependent hybridization 
function 
\begin{equation}
\label{eq: hybridization}
\Delta(\omega)=
(\omega+\iu\eta)I-H^{\mathrm{frag}}
-\Sigma^{\mathrm{imp}}(\omega)
-[G^{\mathrm{cell}}(\omega)]^{-1},
\end{equation}
where $H^{\mathrm{frag}}$ is the quadratic LSWT Hamiltonian 
projected onto the fragment. The impurity self-energy, which 
accounts for magnon--magnon correlations arising from 
$H^{\mathrm{int}}$ within the embedded fragment, is defined 
through the Dyson equation,
\begin{equation}
\label{eq: Dyson}
\Sigma^{\mathrm{imp}}_{\mathrm{out}}(\omega)=
[G_0^{\mathrm{imp}}(\omega)]^{-1}
-[G^{\mathrm{imp}}(\omega)]^{-1},
\end{equation}
where $G^{\mathrm{imp}}(\omega)$ is the interacting Green's 
function obtained by solving the impurity problem in the 
presence of $H^{\mathrm{int}}$, and $G_0^{\mathrm{imp}}(\omega)$ 
is its non-interacting counterpart,
\begin{equation}
G_0^{\mathrm{imp}}(\omega)=
\left[
(\omega+\iu\eta)I-H^{\mathrm{frag}}-\Delta(\omega)
\right]^{-1}.
\end{equation}

Starting from the non-interacting limit, 
$\Sigma^{\mathrm{imp}}(\omega)=0$, the updated self-energy 
is used to reconstruct the cellular Green's function in 
Eqn.~\eqref{eq: lattice GF}.
This procedure is iterated until self-consistency 
between the impurity and cellular Green's functions is achieved as
\begin{equation}
G^{\mathrm{imp}}(\omega)=G^{\mathrm{cell}}(\omega).
\end{equation}

In the non-interacting limit, HP-DMFT exactly recovers the LSWT Green's function of the entire periodic lattice, irrespective of fragment size. 
The computational cost of incorporating many-body correlations, is instead governed by the size of the embedded fragment rather than that of the periodic lattice. 
For instance, the direct evaluation of the second-order self-energy, which formally scales as $\mathcal{O}(N_{\mathrm{lat}}^5)$ in a real-space perturbative treatment of the entire lattice, is reduced to $\mathcal{O}(N_{\mathrm{frag}}^5)$ within HP-DMFT, assuming that the number of bath modes scales linearly with the fragment size. (See detailed analysis in the Supp. Info.)
Here, $N_{\mathrm{lat}}$ and $N_{\mathrm{frag}}$ denote the numbers of spin sites in the lattice and fragment, respectively. 
It has been shown that only a small number of bath modes are needed in DMFT if the fragment size is large enough.~\cite{liebschTemperatureBathSize2011} 
Even more dramatic computational savings can be realized with many-body solvers whose computational cost grows exponentially with system size. 
HP-DMFT thus opens a route to sophisticated many-body treatments of interacting magnons in periodic magnetic materials that would otherwise be computationally prohibitive. 
We discuss the construction and solution of the impurity problem in the following subsections.

\subsection{Impurity Problem}
To construct an explicit Hamiltonian representation of the 
impurity problem, we follow the procedure described in 
Ref.~\citenum{zhuEfficientFormulationInitio2020} to discretize 
$\Delta(\omega)$ into a finite set of $N_b$ bath modes,
\begin{equation}
\label{eq: bath discretization}
\Delta^{\mathrm{bath}}_{ij}(\omega)=
\sum_{b=1}^{N_b}
\frac{V_{ib}V_{jb}^*}{\omega+\iu\eta-\varepsilon_b},
\end{equation}
where $\varepsilon_b$ is the energy of bath mode $b$ and 
$V_{ib}$ is its coupling to fragment site $i$.
To determine these parameters, we introduce the hybridization 
spectral density matrix
\begin{equation}
J^{\mathrm{spec}}(\omega)=
-\frac{\Delta(\omega)-\Delta^\dagger(\omega)}{2\pi\iu}.
\end{equation}
Applying a set of Gauss--Legendre quadrature points to the spectral representation of $\Delta(\omega)$ with $N_q$ nodes $\varepsilon_q$ and 
corresponding weights $w_q$, and diagonalizing 
$J^{\mathrm{spec}}(\varepsilon_q)$ at each node, we obtain
\begin{equation}
\Delta_{ij}(\omega)\approx
\sum_{q=1}^{N_q}\sum_{a=1}^{N}
\frac{w_q\lambda_{qa}u_{i,qa}u_{j,qa}^*}
{\omega+\iu\eta-\varepsilon_q},
\end{equation}
where $\lambda_{qa}$ and $u_{qa}$ are the eigenvalues and 
corresponding eigenvectors of $J^{\mathrm{spec}}(\varepsilon_q)$.
We retain the $N_b$ eigenmodes with the largest spectral 
weights $W_{qa}=w_q\lambda_{qa}$, assigning each retained 
mode a bath energy $\varepsilon_b=\varepsilon_q$ and
fragment--bath couplings $V_{ib}=\sqrt{W_b}\,u_{ib}$.
Convergence with respect to bath discretization can be achieved
by systematically increasing $N_q$ and $N_b$.

Having determined the bath parameters, we augment the quadratic 
fragment Hamiltonian as
\begin{equation}
\label{eq: augmented Hamil}
H^{\mathrm{aug}}=
\begin{pmatrix}
H^{\mathrm{frag}} & V\\
V^\dagger & \boldsymbol{\varepsilon}
\end{pmatrix},
\end{equation}
where $\boldsymbol{\varepsilon}=
\mathrm{diag}(\varepsilon_1,\ldots,\varepsilon_{N_b})$.
For a fragment comprising $N$ spin sites, $H^{\mathrm{aug}}$ 
is a matrix of dimension $(N+N_b)\times(N+N_b)$.
Including the magnon--magnon interactions within the fragment, 
we obtain the full impurity Hamiltonian
\begin{equation}
H^{\mathrm{imp}}=
\sum_{\alpha\beta}
H^{\mathrm{aug}}_{\alpha\beta}
\hat a_\alpha^\dagger\hat a_\beta
+H^{(4)}_{\mathrm{frag}}+H^{(6)}_{\mathrm{frag}},
\end{equation}
where $\alpha$ and $\beta$ both index the total set of fragment and bath modes.

\subsection{Impurity Solver}

The HP-DMFT formulation is independent of the choice of 
impurity solver. In this work, we use many-body perturbation 
theory, retaining self-energy contributions up to the absolute 
order $S^{-1}$, consistent with the truncation of the 
HP-expanded Hamiltonian.
We first diagonalize 
\begin{equation}
\label{eq: diag H^imp}
H^{\mathrm{aug}}=U\Lambda U^\dagger,
\end{equation}
where $\Lambda=\mathrm{diag}(E_1,\ldots,E_{N+N_b})$ and 
$U$ contains the corresponding eigenvectors.
The non-interacting one-particle density matrix projected onto 
the fragment is
\begin{equation}
\rho_{ij}=\langle\hat a_i^\dagger\hat a_j\rangle_0
=\sum_{K=1}^{N+N_b}
U_{iK}^*U_{jK}\,n_K,
\end{equation}
where $n_K=[\exp(\beta E_K)-1]^{-1}$ is the Bose--Einstein 
occupation of augmented mode $K$.

For the perturbative evaluation of the self-energy, it is useful 
to express $H^{(4)}_{\mathrm{frag}}$ and $H^{(6)}_{\mathrm{frag}}$ in terms of symmetrized interaction tensors $W^{(4)}$ and $W^{(6)}$, respectively,
\begin{equation}
\label{eq: symmetric perturbation}
\begin{aligned}
H^{(4)}_{\mathrm{frag}}
&=\frac{1}{(2!)^2}\sum_{pqrs}
W^{(4)}_{pr,qs}
\hat a_p^\dagger\hat a_r^\dagger\hat a_q\hat a_s,\\
H^{(6)}_{\mathrm{frag}}
&=\frac{1}{(3!)^2}\sum_{pqrstu}
W^{(6)}_{prt,qsu}
\hat a_p^\dagger\hat a_r^\dagger\hat a_t^\dagger
\hat a_q\hat a_s\hat a_u,
\end{aligned}
\end{equation}
where all indices run over fragment sites.
First-order self-energies are then obtained by 
contracting interaction tensors with the density matrix 
according to Wick's theorem,~\cite{wickEvaluationCollisionMatrix1950,fetterQuantumTheoryManyparticle2003}
\begin{equation}
\label{eq: 1st self-energy}
\begin{aligned}
\Sigma^{(4),\mathrm{1st}}_{pq}
&=\sum_{rs}W^{(4)}_{pr,qs}\rho_{rs},\\
\Sigma^{(6),\mathrm{1st}}_{pq}
&=\frac{1}{2}\sum_{rstu}
W^{(6)}_{prt,qsu}\rho_{rs}\rho_{tu}.
\end{aligned}
\end{equation}
Note that in practice, we evaluate $\Sigma^{(6),\mathrm{1st}}$ by summing the relevant density matrix contractions over the fragment bonds, whose number scales linearly with $N$, without having to explicitly construct or store $W^{(6)}$.

The second-order self-energy involves two interaction vertices 
and an energy denominator of order $S$.
Thus, a consistent treatment through absolute order $S^{-1}$ 
requires only the leading $\mathcal{O}(S^0)$ quartic interaction 
at second order.
We denote the corresponding interaction tensor by $W'^{(4)}$, 
obtained by neglecting the $\mathcal{O}(S^{-1})$ correction to 
$F^{(4)}_{ij}$ in Eqn.~\eqref{eq: F_operators}.
Transforming the internal indices to the eigenbasis of 
$H^{\mathrm{aug}}$ yields
\begin{equation}
\tilde W'^{(4)}_{pA,BC}
=\sum_{abc}W'^{(4)}_{pa,bc}
U_{aA}^*U_{bB}U_{cC}.
\end{equation}
The second-order self-energy is then given by
\begin{equation}
\label{eq: 2nd self-energy}
\Sigma^{(4),\mathrm{2nd}}_{pq}(\omega)
=\frac{1}{2}\sum_{ABC}
\frac{
\tilde W'^{(4)}_{pA,BC}
\left[\tilde W'^{(4)}_{qA,BC}\right]^*
N_{ABC}
}{
\omega+\iu\eta+E_A-E_B-E_C
},
\end{equation}
where
\begin{equation}
N_{ABC}=
n_A(1+n_B)(1+n_C)-(1+n_A)n_Bn_C.
\end{equation}
The two terms in $N_{ABC}$ account for forward and reverse 
two-magnon scattering processes, subject to energy conservation 
$\omega+E_A=E_B+E_C$.~\cite{banerjeeInteractingDiracMagnons2025,etoFateTopologicalDirac2026} While the first-order contributions to the self energy only produce static shifts in magnon energies, the second-order contribution is dynamical or frequency-dependent, and yields both energy renormalization and finite magnon lifetimes.

Collecting all contributions through absolute order $S^{-1}$, 
we obtain the impurity self-energy
\begin{equation}
\label{eq: self-energy sum}
\Sigma^{\mathrm{imp}}(\omega)=
\Sigma^{(4),\mathrm{1st}}
+\Sigma^{(6),\mathrm{1st}}
+\Sigma^{(4),\mathrm{2nd}}(\omega),
\end{equation}
which is embedded back into the lattice to construct the 
hybridization function for the next iteration of DMFT.

To illustrate the importance of a consistent truncation in powers of $S^{-1}$, we consider two perturbative impurity solvers, summarized in Table~\ref{tab: PT scheme}. Scheme I retains all contributions through $\mathcal{O}(S^{-1})$ in Eqn.~\eqref{eq: self-energy sum}, whereas Scheme II is based on a truncation of the HP Hamiltonian at leading order in $H^{(4)}$. Specifically, Scheme II neglects $\Sigma^{(6),\mathrm{1st}}$ and uses only the leading-order interaction tensor $W'^{(4)}$ in both $\Sigma^{(4),\mathrm{1st}}$ and $\Sigma^{(4),\mathrm{2nd}}(\omega)$, thus retaining some contributions of $\mathcal{O}(S^{-1})$ while neglecting others 
of the same order. While we advocate the consistent truncation adopted in Scheme I, we include Scheme II to facilitate comparison with previous HP-PT studies employing similar truncations.~\cite{etoFateTopologicalDirac2026} As we demonstrate below, retaining all contributions through $\mathcal{O}(S^{-1})$ is crucial for preserving the gapless nature of the magnon spectrum in the absence of anisotropy and external magnetic fields, as well as for accurately capturing the temperature dependence of magnon energy shifts and lifetimes.

\begin{figure*}[t!]
    \centering
    \includegraphics[width=0.95\linewidth]{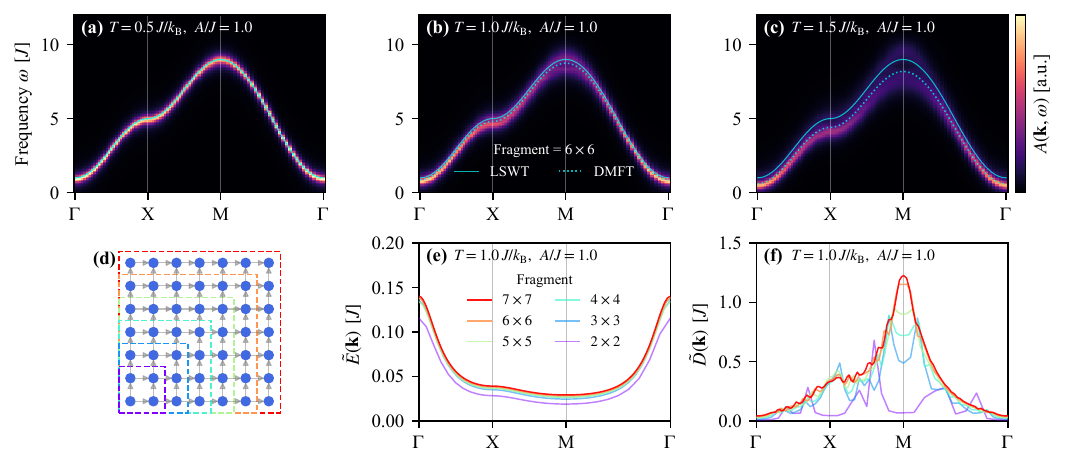}
    \caption{
    Finite-temperature magnon spectra and fragment-size convergence of HP-DMFT for the 2D-SQFM with $S=1$ and $B=0$. (a--c) Magnon spectral functions $A(\kv,\omega)$ at $T=0.5$, 1.0, and $1.5\,J/\boltz$, calculated using a $6\times 6$ fragment with $A/J=1$. All three panels share the same color scale, determined by global spectral height extrema. (d) Fragments of increasing size, ranging from $2\times 2$ to $7\times 7$. Note that exchange interactions (gray arrows) across the fragment boundary are excluded from its respective impurity Hamiltonian.
    (e,f) Convergence of the rescaled magnon   energy shifts $\tilde E(\kv)$ and linewidths $\tilde D(\kv)$ with fragment 
    size at $T=J/\boltz$ and $A/J=1$.
    }
    \label{fig: 2D-SQFM magnon}
\end{figure*}

\begin{figure}
    \centering
    \includegraphics[width=1.0\linewidth]{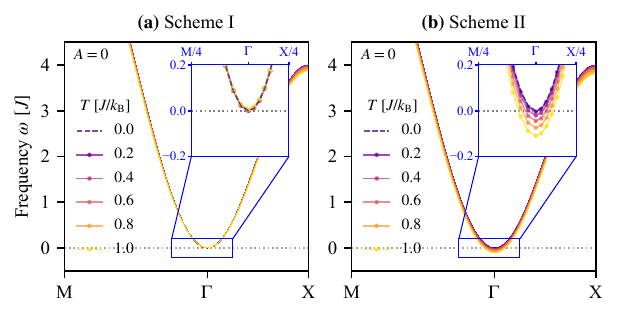}
    \caption{Comparison of Schemes I and II in the isotropic limit ($A=B=0$), using a $6\times 6$ fragment. M/4 and X/4 denote the quarter points along the $\Gamma$--M 
    and $\Gamma$--X paths, respectively. Scheme I preserves the nearly gapless Goldstone mode, whereas Scheme II yields negative magnon energies near $\Gamma$.}
    \label{fig:ward_identity}
\end{figure}

\begin{table}[]
    \centering
    \begin{tabular*}{\columnwidth}{@{\extracolsep{\fill}} c c c c c c c c c @{}}
    \hline\hline
    \multicolumn{2}{c}{PT impurity solver} &  \multicolumn{3}{c}{Scheme I} & & \multicolumn{3}{c}{Scheme II} \\
     \hline
    &  {Term}   & $H^{\mathrm{imp}} $ & $\Sigma^{\mathrm{1st}}$ & $\Sigma^{\mathrm{2nd}}$ & & $H^{\mathrm{imp}} $ & $\Sigma^{\mathrm{1st}}$ & $\Sigma^{\mathrm{2nd}}$ \\
     \hline
     LSWT & $H^{(0)}$ & \checkmark &    &    &  & \checkmark &    &   \\
     LSWT & $H^{(2)}$ & \checkmark &    &     & & \checkmark &    &    \\ 
     Perturbation & $H^{(4)}$ &  & \checkmark & \checkmark$^{\S}$ &  &  & \checkmark$^{\S}$ & \checkmark$^{\S}$ \\
     Perturbation & $H^{(6)}$ &  & \checkmark &  &  &  &  &  \\
     \hline\hline
    \end{tabular*}
    \caption{Truncation of HP-transformed spin Hamiltonian up to the $\mathcal O (S^{-1})$ order in Scheme I, and keeping only the leading terms in $H^{(4)}$ in Scheme II. $^\S$Only the leading  factor $1/4$ or $1/{16}$ is kept. }
    \label{tab: PT scheme}
\end{table}

\begin{figure*}
    \centering
    \includegraphics[width=1.\linewidth]{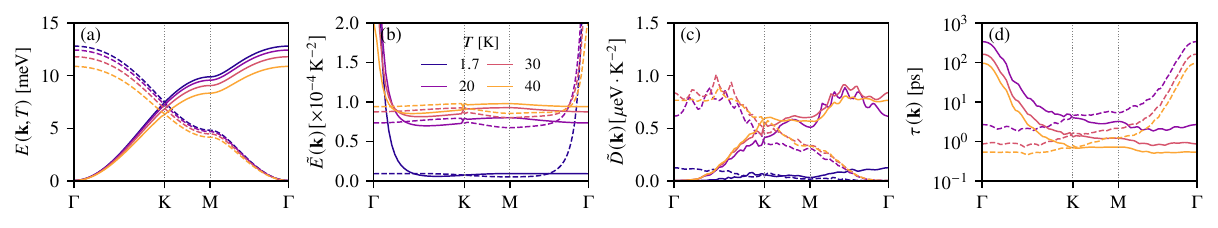}
    \caption{
    Finite-temperature magnon spectra of CrBr$_3$ calculated 
    using HP-DMFT with a $6 \times 6$ fragment, two branches are plotted with solid and dashed curves respectively.
    (a) Magnon dispersion relations at different temperatures.
    (b,c) Rescaled magnon energy shifts $\tilde E(\kv)$ and 
    linewidths $\tilde D(\kv)$, compared with INS measurements from Ref.~\citenum{nikitinThermalEvolutionDirac2022}. The linewidths correspond to the full width at half maximum (FWHM) of the magnon spectral peaks. (d) Corresponding magnon lifetimes $\tau(\kv)$. Lifetime at 1.7 K is much larger than those at 20 K to 40 K, which is not plotted within the given boundary.
    }
    \label{fig: CrBr3 magnon}
\end{figure*}

\begin{figure}
    \centering
    \includegraphics[width=1.0\linewidth]{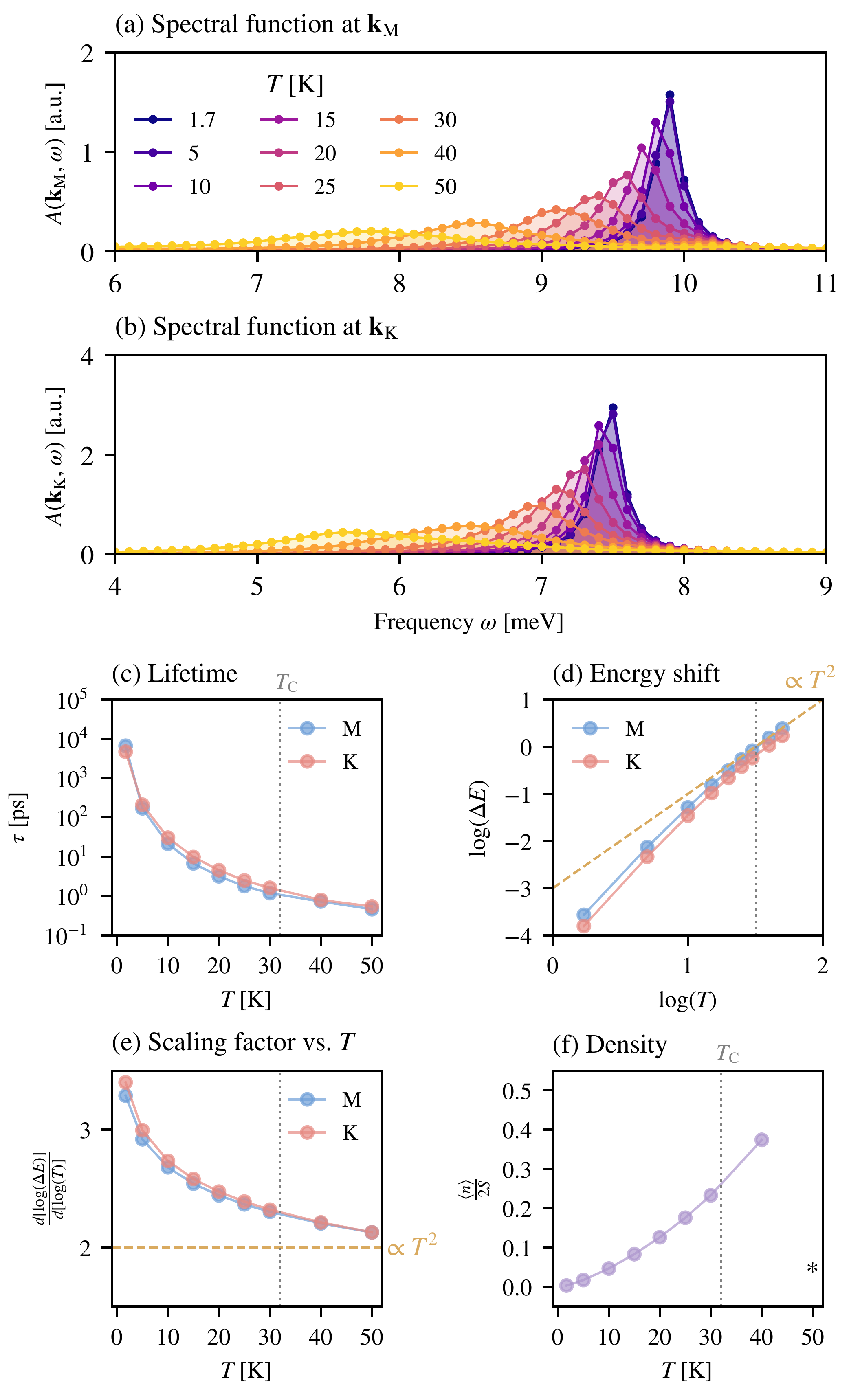}
    \caption{Temperature dependence of magnon spectral properties in CrBr$_3$ calculated using HP-DMFT. (a,b) Magnon spectral functions at the high-symmetry points M (upper branch) and K, respectively, at different temperatures. 
    (c,d) Temperature dependence of magnon lifetimes $\tau$ and logarithm of energy shift $\Delta E$ respectively. 
    (e) Effective temperature scaling exponent calculated as the first derivative $d[\log(\Delta E)]/d[\log T]$ of fitted curves in panel (d).
    (f) Relative magnon population $\langle n\rangle/(2S)$, which diverges at 50~K (asterisk). 
    The orange dashed lines in (d) and (e) indicate quadratic temperature scaling, and the gray dotted lines mark the experimental Curie temperature $T_\mathrm{C}=32\,\mathrm{K}$.~\cite{alyoshinRfSusceptibilitySinglecrystal1997}
    }
    \label{fig: DOS analysis}
\end{figure}

\subsection{Magnon Spectral Properties}

To compare our HP-DMFT predictions with INS measurements, we calculate the finite-temperature magnon spectral function
\begin{equation}
    A(\vk,\omega) = -\tfrac{1}{\pi}\Im[G^\mathrm{lat}(\vk,\omega)].
\end{equation}
Magnon--magnon interactions manifest in the spectral function 
as shifts in the positions and broadening of the spectral peaks, 
reflecting the renormalization of magnon energies and their 
finite lifetimes, respectively. 

Although the interacting magnon dispersion can be obtained by tracing the spectral peaks at each crystal momentum $\kv$, the discretized frequency grid and reduced translational symmetry inherent in cellular embedding can introduce artifacts in the resulting dispersion curves.~\cite{florez-ablanBathParameterizationMultiband2025a}
To obtain smooth dispersions, we instead evaluate the magnon energy renormalization using the static approximation 
\begin{equation}
\label{eq: static correction}
    E^{\mathrm{DMFT}}(\kv,T) = E^{\mathrm{LSWT}}(\kv) 
    + C^\dagger(\kv)\Sigma(\kv,\omega=0)C(\kv).
\end{equation}
where $C(\kv)$ is the matrix of eigenvectors that diagonalizes $H^{\text{LSWT}}(\kv)$.
Fig.~S3 of the Supporting Information shows that the resulting dispersions closely follow those obtained from spectral peak tracing below the Curie temperature \TC.

Assuming isolated Lorentzian peaks of unit spectral weight 
and a slowly varying self-energy, we obtain the magnon linewidth 
as the full width at half maximum (FWHM), consistent with 
experimental convention,~\cite{nikitinThermalEvolutionDirac2022}
\begin{equation}
\label{eq: linewidth}
\begin{aligned}
    D^{\mathrm{FWHM}}(\kv,T)
    &= \lim_{\eta\rightarrow0}
    \frac{2}{\pi A(\kv,E^{\mathrm{DMFT}})}\\
    &= -2\Im[U^\dagger\Sigma(\kv,E^{\mathrm{DMFT}})U].
\end{aligned}
\end{equation}
The corresponding magnon lifetime is given 
by~\cite{bruusManyBodyQuantumTheory2004}
\begin{equation}
    \tau = \frac{\hbar}{D^\mathrm{FWHM}} 
    = -\frac{\hbar}{2\Im[U^\dagger\Sigma(\kv,E^{\mathrm{DMFT}})U]}.
\end{equation}

The temperature dependence of magnon energy shifts and linewidths provides insight into the underlying magnon--magnon interactions. Both quantities are expected to exhibit approximately near quadratic temperature dependence in two-dimensional ferromagnets.~
\cite{pershogubaDiracMagnonsHoneycomb2018,nikitinThermalEvolutionDirac2022} To characterize this behavior and deviations from it, we also introduce the rescaled relative energy shift and linewidth,
\begin{equation}
\label{eq: rescaled energy}
    \tilde E(\kv,T) = 
    \frac{E^{\mathrm{LSWT}}(\kv)-E^{\mathrm{DMFT}}(\kv,T)}
    {E^{\mathrm{LSWT}}(\kv)\,T^2},
\end{equation}
\begin{equation}
\label{eq: rescaled linewidth}
    \tilde D^{\mathrm{FWHM}}(\kv,T)
    = \frac{D^{\mathrm{FWHM}}(\kv,T)}{T^2},
\end{equation}
consistent with the definitions in Refs.~\citenum{nikitinThermalEvolutionDirac2022,etoFateTopologicalDirac2026}.

\section{Results}
Below, we first present HP-DMFT results for a model ferromagnet. We then demonstrate its accuracy and computational efficiency in describing the finite-temperature magnon spectra of CrBr$_3$ through comparisons with experimental measurements and previous theoretical calculations.

\subsection{2D Ferromagnetic Square Lattice}

We first examine the convergence of HP-DMFT with increasing fragment sizes and compare the two perturbative impurity solver schemes introduced in Table~\ref{tab: PT scheme} using the 2D-square ferromagnet (2D-SQFM) as a model system. 
For a fragment of size $n\times n$, we use a supercell of size $10n\times 10n$ and set $N_b=N_q=n^2$, so that the number of bath modes and Gauss-Legendre quadrature nodes scales linearly with the 
number of fragment sites.

Figure~\ref{fig: 2D-SQFM magnon} shows the results for $S=1$, 
$A/J=1$, $B=0$.
Both the rescaled magnon energy shift $\tilde{E}$ and linewidth 
$\tilde{D}$ increase with fragment size, although the former 
converges more rapidly.
The momentum dependence of $\tilde{E}$ remains qualitatively 
similar across all fragment sizes, with nearly overlapping 
curves for $n=5$, 6, and 7.
In contrast, $\tilde{D}$ exhibits a greater sensitivity to 
fragment size, particularly near M, where fragments with 
$n=2$, 3, and 4 yield a spurious convex feature.
The linewidths obtained with $n=6$ and 7 are 
indistinguishable, motivating our choice of a $6\times 6$ 
fragment for subsequent calculations. The rapid convergence of both quantities supports the spatial 
locality approximation to the self-energy in 
Eqn.~\eqref{eq: self-energy approx}.

An important physical constraint on the impurity solver is 
the preservation of the Goldstone mode in the isotropic limit.
For $A=B=0$, the LSWT gap $(2S-1)A+B$ vanishes at $\Gamma$, 
reflecting the invariance of the Hamiltonian under a global 
rotation of the ordered magnetic state, in accordance with 
the Nambu--Goldstone theorem.~
\cite{nambuQuasiParticlesGaugeInvariance1960,goldstoneBrokenSymmetries1962}
In the symmetry-broken description, the interaction-induced 
energy corrections must therefore cancel at $\Gamma$, 
a constraint analogous to the Hugenholtz--Pines 
relation~\cite{hugenholtzGroundStateEnergyExcitation1959,hohenbergMicroscopicTheorySuperfluid1965,fetterQuantumTheoryManyparticle2003}
and the associated Ward 
identity.~\cite{wardIdentityQuantumElectrodynamics1950,fujimotoWardTakahashiIdentityFinite1985,bruusManyBodyQuantumTheory2004}

To examine whether our perturbative solvers satisfy this 
constraint, we perform HP-DMFT calculations with $A=B=0$ 
using a $6\times 6$ fragment and a $60\times 60$ supercell.
As shown in Fig.~\ref{fig:ward_identity}, the two 
schemes exhibit markedly different behavior over the 
temperature range $0.2\leq \boltz T/J\leq 1.0$.
Scheme I preserves the nearly gapless Goldstone mode throughout 
this range, with a maximum energy shift of 
$\Delta E^\Gamma=+8.24\times 10^{-3}\,J$ at $T=J/\boltz$.
The small deviation from exact cancellation may reflect the 
increasing importance of higher-order contributions at elevated 
temperatures.
In contrast, Scheme II yields negative magnon energies near 
$\Gamma$, reaching $\Delta E^\Gamma=-0.120\,J$ at the same 
temperature, which seems indicative of an inconsistent treatment of magnon-magnon correlations within the fragment.

The markedly different behavior of the two schemes underscores the importance of consistently retaining all self-energy 
contributions through the same order in the inverse spin magnitude, in this case $\mathcal{O}(S^{-1})$, to preserve the gapless nature of the magnon spectrum. 
We therefore advocate Scheme I as the minimal perturbative description that consistently accounts for both thermal energy 
renormalization and finite magnon lifetimes.
Importantly, the additional contributions retained in Scheme I come at negligible computational expense, as the cost of the 
impurity solver remains dominated by 
$\Sigma^{(4),\mathrm{2nd}}(\omega)$.

\subsection{CrBr$_3$}

\begin{table}[]
    \centering
    \begin{tabular*}{\columnwidth}{@{\extracolsep{\fill}} l S[table-format=-1.3] S[table-format=-1.3] @{}}
    \hline\hline
    Parameters & {CrBr$_3$}  \\
    \hline
    $S$\hfill [$\hbar$] &  1.5       \\
    $J_1$\hfill [meV] &  1.485       \\        $J_2$\hfill [meV] &  0.077       \\
    $J_3$\hfill [meV] & -0.068       \\
    $A$\hfill [meV]   &  0.028       \\
    \hline\hline
    \end{tabular*}
    \caption{Ferromagnetic exchange interactions and single-ion anisotropy in monolayer CrBr$_3$.~\cite{nikitinThermalEvolutionDirac2022} }
    \label{tab: CrX3 parameters}
\end{table}

We now apply HP-DMFT to CrBr$_3$, a layered insulator with ferromagnetic ordering in each layer. In 2022, Nikitin \textit{et al.} investigated the thermal evolution of magnon spectra in monolayer CrBr$_3$ using INS,~\cite{nikitinThermalEvolutionDirac2022} which provides a quantitative experimental benchmark for our method. Since this experiment observed negligible out-of-plane magnon dispersion, we treat CrBr$_3$ as a two-dimensional ferromagnet, with two Cr$^{3+}$ ions per primitive unit cell of the honeycomb lattice, each carrying a spin $S=3/2$.

Fig.~\ref{fig: overview}(a) shows the honeycomb lattice of CrBr$_3$ and the corresponding spin Hamiltonian parameters are listed in Table~\ref{tab: CrX3 parameters}.
Based on our analysis of 2D-SQFM, we employ Scheme I 
throughout the calculations reported here. 
We obtain converged results using a $6 \times 6$ fragment comprising 72 spin sites, constructed from a $90\times 90$ supercell, and $N_b=N_q=72$.
Systematic convergence tests with respect to these parameters are presented in Fig.~S2 of the Supporting Information.
Calculations are performed over a temperature range from 1.7 K to 50 K.

Fig.~\ref{fig: CrBr3 magnon} presents the finite-temperature 
magnon dispersions, rescaled energy shifts, linewidths, and lifetimes obtained from HP-DMFT. 
Away from $\Gamma$, the measured $\tilde E$ exhibits little momentum dependence for either magnon branch, with values slightly below $1.0\times 10^{-4}$ K$^{-2}$ between 20 and 40 K.
HP-DMFT quantitatively reproduces this behavior, with 
$\tilde E$ increasing slightly from approximately 
$0.7\times 10^{-4}$ to $1.0\times 10^{-4}$ K$^{-2}$ over 
the same temperature range.
The weak temperature dependence of $\tilde E$ in both 
experiment and theory reflects the approximately quadratic 
scaling of the relative magnon energy shift.~\cite{nikitinThermalEvolutionDirac2022}

HP-DMFT also captures the pronounced enhancement of 
$\tilde E$ near $\Gamma$, where the small magnon gap 
amplifies the relative energy renormalization of the lower 
branch. The calculated features are sharper and occur 
closer to $\Gamma$ than those observed experimentally.
A quantitative comparison in this region is, however, 
limited by the experimental resolution and the neglect 
of long-range dipole--dipole interactions in our Hamiltonian, 
which can become important in the long-wavelength limit.
The calculated rescaled linewidths between 20 and 40 K 
are also in quantitative agreement with the INS measurements, 
reproducing both their momentum dependence and magnitude.

To assess the accuracy of the embedding approximation, we also compare our results with the recent HP-PT calculations of Eto \textit{et al.},~\cite{etoFateTopologicalDirac2026}
specifically their ``Hartree + full sunset diagram'' approximation (Fig.~18 of Appendix F in 
Ref.~\citenum{etoFateTopologicalDirac2026}).
Despite restricting the explicit treatment of 
magnon--magnon interactions to a small fragment, HP-DMFT reproduces the momentum and temperature dependence of the energy shifts and linewidths obtained from lattice-wide HP-PT. 
The linewidths are in quantitative agreement once the 
factor-of-two difference between the half width at half maximum (HWHM) reported in Ref.~\citenum{etoFateTopologicalDirac2026} and the FWHM reported here is accounted for.
HP-PT, however, systematically overestimates $\tilde E$ relative to HP-DMFT and experiment.
HP-DMFT calculations using Scheme II, presented in Fig.~S5 of the Supp. Info., yield results similar to those obtained from HP-PT between 20 K to 40 K, suggesting that these differences primarily arise from the truncation of the HP expansion rather than the embedding approximation. 

Remarkably, HP-DMFT achieves this level of quantitative agreement with experiment while confining the explicit many-body treatment to a $6 \times 6$ fragment. As a reference, previous theoretical calculations seem to have used periodic supercells larger than $72 \times 72$.~\cite{etoFateTopologicalDirac2026}  
Fig.~S1 of the Supporting Information shows the wall-clock time as a function of fragment size. A calculation using a $6 \times 6$ fragment converged in 8 iterations, requiring only approximately 12 minutes of wall time on 40 CPU cores. 
This combination of quantitative accuracy and computational efficiency highlights the potential of HP-DMFT for studying interacting magnons in considerably more complex magnetic materials.

To further examine  the thermal 
evolution of magnon spectral properties, we consider spectral functions at M (upper branch) 
and K, respectively shown in Figs.~\ref{fig: DOS analysis}(a,b).
With increasing temperature, enhanced 
magnon--magnon interactions lead to the softening and broadening 
of the spectral peaks. 
The corresponding energy shifts and 
linewidths (Figs.~S4 of the Supp. Info.) exhibit 
approximately quadratic temperature dependence over much of 
the temperature range below the experimental Curie temperature 
$T_\mathrm{C}=32\,\mathrm{K}$.~
\cite{alyoshinRfSusceptibilitySinglecrystal1997}
The magnon lifetimes [Fig.~\ref{fig: DOS analysis}(c)] decrease 
by more than two orders of magnitude, from approximately 
0.2 ns at 5 K to 1 ps near 35 K, illustrating the dramatic 
enhancement of magnon--magnon scattering with increasing 
temperature.

Of particular interest is the departure from quadratic scaling 
of the energy shifts at low temperatures, as illustrated in 
Figs.~\ref{fig: DOS analysis}(d,e).
The anisotropy-induced magnon gap at $\Gamma$ suppresses the 
thermal magnon population, resulting in a stronger temperature 
dependence of the energy renormalization.
Eto \textit{et al.}~\cite{etoFateTopologicalDirac2026} anticipated 
this behavior, including an effective cubic temperature 
dependence when the thermal energy becomes comparable to the 
magnon gap, although this crossover was not explicitly resolved 
in their HP-PT calculations. HP-DMFT captures the progressive increase in the scaling exponent from approximately two to beyond three upon cooling.

Finally, we examine the relative magnon population $\langle n\rangle/(2S)$, which provides a measure of the validity of the truncated HP expansion at a given temperature.
As shown in Fig.~\ref{fig: DOS analysis}(f), this quantity remains below 0.1 for temperatures below 15 K but increases to 0.23 at 30 K, suggesting that higher-order contributions 
to the HP expansion and self-energy become increasingly important near $T_\mathrm{C}$.
More detailed analysis can be found in Supp. Info.~S6. 
At 50 K, the calculated magnon population diverges, reflecting the instability of the ferromagnetically ordered reference 
state at the present level of approximation.
As demonstrated in this work, the dramatic reduction in computational cost afforded by HP-DMFT makes it possible to systematically incorporate higher-order contributions to the HP expansion and employ more accurate impurity solvers~\cite{Kundu2023} that would otherwise be computationally prohibitive in lattice-wide treatments.

\section{Conclusions}
In this paper, we introduced HP-DMFT, a quantum dynamical embedding framework for the efficient simulation of interacting magnons in periodic materials. For 2D ferromagnets, we demonstrate rapid convergence of the magnon self-energy with fragment size, enabling an accurate description of finite-temperature magnon spectra at a fraction of the computational cost of lattice-wide many-body treatments. Specifically for CrBr$_3$, we find remarkable quantitative agreement of the calculated magnon energy shifts and linewidths with those extracted from recent INS measurements. Together, these results substantiate the central premise of HP-DMFT that magnon--magnon correlations can be accurately captured within a relatively small embedded fragment without compromising the collective magnon structure and symmetry of the periodic lattice.

Our results further establish the importance of consistently retaining self-energy contributions through a given order in the spin magnitude, i) for preserving gapless magnons in isotropic ferromagnets and ii) for capturing the correct temperature dependence of magnon energy shifts and linewidths. Importantly, the favorable computational scaling of HP-DMFT makes the inclusion of higher-order many-body contributions and the use of sophisticated impurity solvers significantly more tractable, paving the way for accurate simulations of the quantum dynamics of interacting magnons in increasingly complex magnetic materials.

Although the present work focuses on ferromagnets, HP-DMFT is broadly applicable to other magnetic architectures, \textit{i.e.}, antiferromagnets, ferrimagnets, and altermagnets.~\cite{Chumak2015, barman2021MagnonicsRoadmap2021, Serha2026} Going beyond magnetic exchange and anisotropy to include DMI~\cite{koretsuneFirstPrinciplesEvaluationDzyaloshinskii2018,verbaHamiltonianFormalismNonlinear2019,camleyConsequencesDzyaloshinskiiMoriyaInteraction2023,kuepferlingMeasuringInterfacialDzyaloshinskiiMoriya2023} and long-range magnetic dipole--dipole interactions~\cite{wangMagneticDipoledipoleInteraction2018, solovyevLongrangeMagneticInteraction2026, kiemCrucialRoleMagnetic2026} will further enable investigations of the interplay of spin-orbit coupling,~\cite{zakeriMagnonLifetimesFe1102012,soumyanarayananEmergentPhenomenaInduced2016,liuSpinorbitCouplingLinear2020,yanTwistedSurfaceMagnons2025} magnon topology,~\cite{chenTopologicalSpinExcitations2018,zhuTopologicalMagnonInsulators2021,luTopologicalPhaseTransitions2021a,leeSpinorbitCouplingControlled2026a,etoFateTopologicalDirac2026} and collective spin dynamics.~\cite{kitagawaSqueezedSpinStates1993,liCollectiveSpinLightLightMediated2022,ainsworthAnalyticalTheoryHigherOrder2026}
Work along these directions is currently in progress in our group.

\begin{acknowledgments}
This work was supported by startup funds provided by The Ohio State University. All calculations were performed using computational resources provided by the Ohio Supercomputer Center under Project No.~PAS-3479. SK thanks L. Robert Baker, Joshua Goldberger, and Timothy C. Berkelbach for helpful discussions.
\end{acknowledgments}

\section*{Data Availability Statement}

All datasets produced in this work are available from the corresponding author upon reasonable request.

\section{References} 

\bibliography{embed}

@unpublished{wen2026dmi,
  author = {Wen, Ming and Kundu, Sohang},
  title  = {Finite-Temperature Renormalization of Topological Gaps in {2D} Chromium-based Magnetic Materials},
  note   = {In preparation},
  year   = {2026}
}

@article{Otsuki2013,
  title = {Dynamical mean-field theory for quantum spin systems: Test of solutions for magnetically ordered states},
  author = {Otsuki, Junya and Kuramoto, Yoshio},
  journal = {Phys. Rev. B},
  volume = {88},
  issue = {2},
  pages = {024427},
  numpages = {7},
  year = {2013},
  month = {Jul},
  publisher = {American Physical Society},
  doi = {10.1103/PhysRevB.88.024427},
  url = {https://link.aps.org/doi/10.1103/PhysRevB.88.024427}
}

@article{Holstein1940,
  title = {Field Dependence of the Intrinsic Domain Magnetization of a Ferromagnet},
  author = {Holstein, T. and Primakoff, H.},
  journal = {Phys. Rev.},
  volume = {58},
  issue = {12},
  pages = {1098--1113},
  numpages = {0},
  year = {1940},
  month = {Dec},
  publisher = {American Physical Society},
  doi = {10.1103/PhysRev.58.1098},
  url = {https://link.aps.org/doi/10.1103/PhysRev.58.1098}
}

@article{Toth2015,
doi = {10.1088/0953-8984/27/16/166002},
url = {https://doi.org/10.1088/0953-8984/27/16/166002},
year = {2015},
month = {mar},
publisher = {IOP Publishing},
volume = {27},
number = {16},
pages = {166002},
author = {Toth, S and Lake, B},
title = {Linear spin wave theory for single-Q incommensurate magnetic structures},
journal = {J. Phys.: Condens. Matter}
}

@article{Liu2026,
  title = {Projected Holstein-Primakoff boson representation of quantum spins for spin wave theory},
  author = {Liu, Ke and Xiong, Fangyu and Wang, Fa},
  journal = {Phys. Rev. B},
  volume = {113},
  issue = {2},
  pages = {024413},
  numpages = {12},
  year = {2026},
  month = {Jan},
  publisher = {American Physical Society},
  doi = {10.1103/gckn-mc7w},
  url = {https://link.aps.org/doi/10.1103/gckn-mc7w}
}

@article{Manousakis1991,
  title = {The spin-\textonehalf{} Heisenberg antiferromagnet on a square lattice and its application to the cuprous oxides},
  author = {Manousakis, Efstratios},
  journal = {Rev. Mod. Phys.},
  volume = {63},
  issue = {1},
  pages = {1--62},
  numpages = {0},
  year = {1991},
  month = {Jan},
  publisher = {American Physical Society},
  doi = {10.1103/RevModPhys.63.1},
  url = {https://link.aps.org/doi/10.1103/RevModPhys.63.1}
}

@article{Oguchi1960,
  title = {Theory of Spin-Wave Interactions in Ferro- and Antiferromagnetism},
  author = {Oguchi, Takehiko},
  journal = {Phys. Rev.},
  volume = {117},
  issue = {1},
  pages = {117--123},
  numpages = {0},
  year = {1960},
  month = {Jan},
  publisher = {American Physical Society},
  doi = {10.1103/PhysRev.117.117},
  url = {https://link.aps.org/doi/10.1103/PhysRev.117.117}
}

@book{Auerbach1994,
  author = {Auerbach, Assa},
  title = {Interacting Electrons and Quantum Magnetism},
  publisher = {Springer},
  year = {1994},
  series = {Graduate Texts in Contemporary Physics}
}

@article{Zhitomirsky2013,
  author = {Zhitomirsky, M. E. and Chernyshev, A. L.},
  title = {Colloquium: Spontaneous magnon decays},
  journal = {Rev. Mod. Phys.},
  volume = {85},
  pages = {219--242},
  year = {2013},
  doi = {10.1103/RevModPhys.85.219}
}

@article{Grassser2021,
  author = {Gr\"a\ss{}er, Timo and Bleicker, Philip and Hering, Dag-Bj{"o}rn and Yarmohammadi, Mohsen and Uhrig, G{"o}tz S.},
  title = {Dynamic mean-field theory for dense spin systems at infinite temperature},
  journal = {Phys. Rev. Research},
  volume = {3},
  pages = {043168},
  year = {2021},
  doi = {10.1103/PhysRevResearch.3.043168}
}

@article{Georges1996,
  author = {Georges, Antoine and Kotliar, Gabriel and Krauth, Werner and Rozenberg, Marcelo J.},
  title = {Dynamical mean-field theory of strongly correlated fermion systems and the limit of infinite dimensions},
  journal = {Rev. Mod. Phys.},
  volume = {68},
  pages = {13--125},
  year = {1996},
  doi = {10.1103/RevModPhys.68.13}
}

@article{Chumak2015,
  author = {Chumak, A. V. and Vasyuchka, V. I. and Serga, A. A. and Hillebrands, B.},
  title = {Magnon spintronics},
  journal = {Nature Physics},
  volume = {11},
  pages = {453--461},
  year = {2015},
  doi = {10.1038/nphys3347}
}

@article{Chumak2022,
  title = {Advances in {{Magnetics Roadmap}} on {{Spin-Wave Computing}}},
  author = {Chumak, A. V. and Kabos, P. and Wu, M. and Abert, C. and Adelmann, C. and Adeyeye, A. O. and {\AA}kerman, J. and Aliev, F. G. and Anane, A. and Awad, A. and Back, C. H. and Barman, A. and Bauer, G. E. W. and Becherer, M. and Beginin, E. N. and Bittencourt, V. A. S. V. and Blanter, Y. M. and Bortolotti, P. and Boventer, I. and Bozhko, D. A. and Bunyaev, S. A. and Carmiggelt, J. J. and Cheenikundil, R. R. and Ciubotaru, F. and Cotofana, S. and Csaba, G. and Dobrovolskiy, O. V. and Dubs, C. and Elyasi, M. and Fripp, K. G. and Fulara, H. and Golovchanskiy, I. A. and {Gonzalez-Ballestero}, C. and Graczyk, P. and Grundler, D. and Gruszecki, P. and Gubbiotti, G. and Guslienko, K. and Haldar, A. and Hamdioui, S. and Hertel, R. and Hillebrands, B. and Hioki, T. and Houshang, A. and Hu, C.-M. and Huebl, H. and Huth, M. and Iacocca, E. and Jungfleisch, M. B. and Kakazei, G. N. and Khitun, A. and Khymyn, R. and Kikkawa, T. and Kl{\"a}ui, M. and Klein, O. and K{\l}os, J. W. and Knauer, S. and Koraltan, S. and Kostylev, M. and Krawczyk, M. and Krivorotov, I. N. and Kruglyak, V. V. and {Lachance-Quirion}, D. and Ladak, S. and Lebrun, R. and Li, Y. and Lindner, M. and Mac{\^e}do, R. and Mayr, S. and Melkov, G. A. and Mieszczak, S. and Nakamura, Y. and Nembach, H. T. and Nikitin, A. A. and Nikitov, S. A. and Novosad, V. and Ot{\'a}lora, J. A. and Otani, Y. and Papp, A. and Pigeau, B. and Pirro, P. and Porod, W. and Porrati, F. and Qin, H. and Rana, B. and Reimann, T. and Riente, F. and {Romero-Isart}, O. and Ross, A. and Sadovnikov, A. V. and Safin, A. R. and Saitoh, E. and Schmidt, G. and Schultheiss, H. and Schultheiss, K. and Serga, A. A. and Sharma, S. and Shaw, J. M. and Suess, D. and Surzhenko, O. and Szulc, K. and Taniguchi, T. and Urb{\'a}nek, M. and Usami, K. and Ustinov, A. B. and {van der Sar}, T. and {van Dijken}, S. and Vasyuchka, V. I. and Verba, R. and Kusminskiy, S. Viola and Wang, Q. and Weides, M. and Weiler, M. and Wintz, S. and Wolski, S. P. and Zhang, X.},
  year = 2022,
  month = jun,
  journal = {IEEE Transactions on Magnetics},
  volume = {58},
  number = {6},
  pages = {1--72},
  issn = {1941-0069},
  doi = {10.1109/TMAG.2022.3149664},
  urldate = {2026-12-03}
}

@article{LachanceQuirion2019,
  author = {Lachance-Quirion, Dany and Tabuchi, Yutaka and Gloppe, Arnaud and Usami, Koji and Nakamura, Yasunobu},
  title = {Hybrid quantum systems based on magnonics},
  journal = {Appl. Phys. Express},
  volume = {12},
  pages = {070101},
  year = {2019},
  doi = {10.7567/1882-0786/ab248d}
}

@article{Baltz2018,
  author = {Baltz, V. and Manchon, A. and Tsoi, M. and Moriyama, T. and Ono, T. and Tserkovnyak, Y.},
  title = {Antiferromagnetic spintronics},
  journal = {Rev. Mod. Phys.},
  volume = {90},
  pages = {015005},
  year = {2018},
  doi = {10.1103/RevModPhys.90.015005}
}

@article{Fleury1968,
  author = {Fleury, P. A. and Loudon, R.},
  title = {Scattering of Light by One- and Two-Magnon Excitations},
  journal = {Phys. Rev.},
  volume = {166},
  pages = {514--530},
  year = {1968},
  doi = {10.1103/PhysRev.166.514}
}

@article{Pal2023,
  title = {Theoretical Analysis of Multimagnon Excitations in Resonant Inelastic X-Ray Scattering Spectra of Two-Dimensional Antiferromagnets},
  author = {Pal, Subhajyoti and Kumar, Umesh and {Prabhakar} and Mukherjee, Anamitra},
  year = 2023,
  month = dec,
  journal = {Phys. Rev. B},
  volume = {108},
  number = {21},
  pages = {214405},
  publisher = {American Physical Society},
  doi = {10.1103/PhysRevB.108.214405},
  urldate = {2026-12-03}
}

@Article{Song2025,
  title = {Single-Shot Magnon Interference in a Magnon-Superconducting-Resonator Hybrid Circuit},
  author = {Song, Moojune and Polakovic, Tomas and Lim, Jinho and Cecil, Thomas W. and Pearson, John and Divan, Ralu and Kwok, Wai-Kwong and Welp, Ulrich and Hoffmann, Axel and Kim, Kab-Jin and Novosad, Valentine and Li, Yi},
  year = 2025,
  month = apr,
  journal = {Nature Communications},
  volume = {16},
  number = {1},
  pages = {3649},
  publisher = {Nature Publishing Group},
  issn = {2041-1723},
  doi = {10.1038/s41467-025-58482-2},
  urldate = {2026-12-03},
  copyright = {2025 UChicago Argonne, LLC, Operator of Argonne National Laboratory 2025},
  langid = {english}
}

@Article{Khitun2025,
  title = {Magnonic Memory and Logic Devices: {{From}} Proposal to Device},
  shorttitle = {Magnonic Memory and Logic Devices},
  author = {Khitun, Alexander},
  year = 2025,
  month = jul,
  journal = {Applied Physics Letters},
  volume = {127},
  number = {2},
  pages = {020501},
  issn = {0003-6951, 1077-3118},
  doi = {10.1063/5.0276047},
  urldate = {2026-12-03},
  langid = {english}
}

@Article{Balinskyy2024,
  title = {Magnonic Combinatorial Memory},
  author = {Balinskyy, Mykhaylo and Khitun, Alexander},
  year = 2024,
  month = feb,
  journal = {npj Spintronics},
  volume = {2},
  number = {1},
  pages = {2},
  publisher = {Nature Publishing Group},
  issn = {2948-2119},
  doi = {10.1038/s44306-023-00005-0},
  urldate = {2026-12-03},
  copyright = {2024 The Author(s)},
  langid = {english}
}

@article{Elnaggar2023,
  title = {Magnetic Excitations beyond the Single- and Double-Magnons},
  author = {Elnaggar, Hebatalla and Nag, Abhishek and Haverkort, Maurits W. and {Garcia-Fernandez}, Mirian and Walters, Andrew and Wang, Ru-Pan and Zhou, Ke-Jin and {de Groot}, Frank},
  year = 2023,
  month = may,
  journal = {Nature Communications},
  volume = {14},
  number = {1},
  pages = {2749},
  publisher = {Nature Publishing Group},
  issn = {2041-1723},
  doi = {10.1038/s41467-023-38341-8},
  urldate = {2026-12-03},
  copyright = {2023 The Author(s)},
  langid = {english}
}

@article{Winter2017,
  title = {Breakdown of Magnons in a Strongly Spin-Orbital Coupled Magnet},
  author = {Winter, Stephen M. and Riedl, Kira and Maksimov, Pavel A. and Chernyshev, Alexander L. and Honecker, Andreas and Valent{\'i}, Roser},
  year = 2017,
  month = oct,
  journal = {Nature Communications},
  volume = {8},
  number = {1},
  pages = {1152},
  publisher = {Nature Publishing Group},
  issn = {2041-1723},
  doi = {10.1038/s41467-017-01177-0},
  urldate = {2026-12-03},
  copyright = {2017 The Author(s)},
  langid = {english}
}

@article{Yuan2022,
  author  = {Yuan, H. Y. and Cao, Yunshan and Kamra, Akashdeep and Duine, Rembert A. and Yan, Peng},
  title   = {Quantum magnonics: When magnon spintronics meets quantum information science},
  journal = {Phys. Rep.},
  volume  = {965},
  pages   = {1--74},
  year    = {2022},
  doi     = {10.1016/j.physrep.2022.03.002}
}

@article{Serha2026,
    author = {Serha, Rostyslav O. and Dubs, Carsten and Chumak, Andrii V.},
    title = {Magnetic materials for quantum magnonics},
    journal = {APL Materials},
    volume = {14},
    number = {3},
    pages = {030901},
    year = {2026},
    month = {03},
    issn = {2166-532X},
    doi = {10.1063/5.0306423},
    url = {https://doi.org/10.1063/5.0306423}
}

@Article{Bloch1930,
  author    = {Bloch, F.},
  journal   = {Zeitschrift für Physik},
  title     = {Zur Theorie des Ferromagnetismus},
  year      = {1930},
  issn      = {1434-601X},
  month     = Mar,
  number    = {3-4},
  pages     = {206--219},
  volume    = {61},
  doi       = {10.1007/bf01339661},
  publisher = {Springer Science and Business Media LLC},
}

@article{alyoshinRfSusceptibilitySinglecrystal1997,
  title = {Rf Susceptibility of Single-Crystal {{CrBr}} 3 near the {{Curie}} Temperature},
  author = {Alyoshin, V. A. and Berezin, V. A. and Tulin, V. A.},
  year = 1997,
  month = jul,
  journal = {Phys. Rev. B},
  volume = {56},
  number = {2},
  pages = {719--725},
  issn = {0163-1829, 1095-3795},
  doi = {10.1103/PhysRevB.56.719},
  urldate = {2026-11-09},
  copyright = {http://link.aps.org/licenses/aps-default-license},
  langid = {english}
}

@article{banerjeeInteractingDiracMagnons2025,
  title = {Interacting {{Dirac}} Magnons in the van Der {{Waals}} Ferromagnet $\mathrm{CrBr}_3$},
  author = {Banerjee, Saikat and Humeniuk, Stephan},
  year = 2025,
  month = sep,
  journal = {Phys. Rev. B},
  volume = {112},
  number = {9},
  pages = {094407},
  publisher = {American Physical Society},
  doi = {10.1103/llz4-5k6g},
  urldate = {2026-12-03}
}

@book{bruusManyBodyQuantumTheory2004,
  title = {Many-{{Body Quantum Theory}} in {{Condensed Matter Physics}}: {{An Introduction}}},
  shorttitle = {Many-{{Body Quantum Theory}} in {{Condensed Matter Physics}}},
  author = {Bruus, Henrik and Flensberg, Karsten},
  year = 2004,
  month = sep,
  publisher = {OUP Oxford},
  googlebooks = {CktuBAAAQBAJ},
  isbn = {978-0-19-856633-5},
  langid = {english}
}

@article{chenMagneticFieldEffect2021,
  title = {Magnetic {{Field Effect}} on {{Topological Spin Excitations}} in $\mathrm{CrI}_3$},
  author = {Chen, Lebing and Chung, Jae-Ho and Stone, Matthew B. and Kolesnikov, Alexander I. and Winn, Barry and Garlea, V. Ovidiu and Abernathy, Douglas L. and Gao, Bin and Augustin, Mathias and Santos, Elton J. G. and Dai, Pengcheng},
  year = 2021,
  month = aug,
  journal = {Phys. Rev. X},
  volume = {11},
  number = {3},
  pages = {031047},
  publisher = {American Physical Society},
  doi = {10.1103/PhysRevX.11.031047},
  urldate = {2026-11-09}
}

@article{chenTopologicalSpinExcitations2018,
  title = {Topological {{Spin Excitations}} in {{Honeycomb Ferromagnet CrI}}$_3$},
  author = {Chen, Lebing and Chung, Jae-Ho and Gao, Bin and Chen, Tong and Stone, Matthew B. and Kolesnikov, Alexander I. and Huang, Qingzhen and Dai, Pengcheng},
  year = 2018,
  month = nov,
  journal = {Phys. Rev. X},
  volume = {8},
  number = {4},
  pages = {041028},
  issn = {2160-3308},
  doi = {10.1103/PhysRevX.8.041028},
  urldate = {2026-09-29},
  langid = {english}
}

@article{chibaniSelfconsistentGreensFunction2016,
  title = {Self-Consistent {{Green}}'s Function Embedding for Advanced Electronic Structure Methods Based on a Dynamical Mean-Field Concept},
  author = {Chibani, Wael and Ren, Xinguo and Scheffler, Matthias and Rinke, Patrick},
  year = 2016,
  month = apr,
  journal = {Phys. Rev. B},
  volume = {93},
  number = {16},
  pages = {165106},
  issn = {2469-9950, 2469-9969},
  doi = {10.1103/PhysRevB.93.165106},
  urldate = {2026-11-09},
  copyright = {http://link.aps.org/licenses/aps-default-license},
  langid = {english}
}

@article{dysonGeneralTheorySpinWave1956,
  title = {General {{Theory}} of {{Spin-Wave Interactions}}},
  author = {Dyson, Freeman J.},
  year = 1956,
  month = jun,
  journal = {Phys. Rev.},
  volume = {102},
  number = {5},
  pages = {1217--1230},
  issn = {0031-899X},
  doi = {10.1103/PhysRev.102.1217},
  urldate = {2026-11-10},
  copyright = {http://link.aps.org/licenses/aps-default-license},
  langid = {english}
}

@article{dzyaloshinskyThermodynamicTheoryWeak1958,
  title = {A Thermodynamic Theory of ``Weak'' Ferromagnetism of Antiferromagnetics},
  author = {Dzyaloshinsky, I.},
  year = 1958,
  month = jan,
  journal = {J. Phys. Chem. Solids},
  volume = {4},
  number = {4},
  pages = {241--255},
  issn = {00223697},
  doi = {10.1016/0022-3697(58)90076-3},
  urldate = {2026-11-09},
  copyright = {https://www.elsevier.com/tdm/userlicense/1.0/},
  langid = {english}
}

@article{etoFateTopologicalDirac2026,
  title = {Fate of {{Topological Dirac Magnons}} in van Der {{Waals Ferromagnets}} at {{Finite Temperature}}},
  author = {Eto, Rintaro and {Salgado-Linares}, Ignacio and Mochizuki, Masahito and Knolle, Johannes and Mook, Alexander},
  year = 2026,
  month = jun,
  journal = {Phys. Rev. X},
  volume = {16},
  number = {2},
  pages = {021053},
  issn = {2160-3308},
  doi = {10.1103/tbh2-jq9r},
  urldate = {2026-09-16},
  langid = {english}
}

@book{fetterQuantumTheoryManyparticle2003,
  title = {Quantum {{Theory}} of {{Many}}-Particle {{Systems}}},
  author = {Fetter, Alexander L. and Walecka, John Dirk},
  year = 2003,
  month = jun,
  publisher = {Courier Corporation},
  googlebooks = {0wekf1s83b0C},
  isbn = {978-0-486-42827-7},
  langid = {english}
}

@article{florez-ablanBathParameterizationMultiband2025a,
  title = {Bath Parameterization in Multiband Cluster Dynamical Mean-Field Theory},
  author = {{Florez-Ablan}, Diego and {Mejuto-Zaera}, Carlos and Capone, Massimo},
  year = 2025,
  month = aug,
  journal = {Phys. Rev. B},
  volume = {112},
  number = {8},
  pages = {085153},
  issn = {2469-9950, 2469-9969},
  doi = {10.1103/lnhv-kvy4},
  urldate = {2026-12-03},
  langid = {english}
}

@article{fujimotoWardTakahashiIdentityFinite1985,
  title = {Ward-{{Takahashi}} Identity at Finite Temperature},
  author = {Fujimoto, Y. and Shigemoto, K.},
  year = 1985,
  month = nov,
  journal = {J. Phys. A: Math. Gen.},
  volume = {18},
  number = {16},
  pages = {3259},
  issn = {0305-4470},
  doi = {10.1088/0305-4470/18/16/025},
  urldate = {2026-11-10},
  langid = {english}
}

@article{goldstoneBrokenSymmetries1962,
  title = {Broken {{Symmetries}}},
  author = {Goldstone, Jeffrey and Salam, Abdus and Weinberg, Steven},
  year = 1962,
  month = aug,
  journal = {Phys. Rev.},
  volume = {127},
  number = {3},
  pages = {965--970},
  publisher = {American Physical Society},
  doi = {10.1103/PhysRev.127.965},
  urldate = {2026-11-10}
}

@article{hohenbergMicroscopicTheorySuperfluid1965,
  title = {Microscopic Theory of Superfluid Helium},
  author = {Hohenberg, P. C and Martin, P. C},
  year = 1965,
  month = sep,
  journal = {Ann. Phys.},
  volume = {34},
  number = {2},
  pages = {291--359},
  issn = {0003-4916},
  doi = {10.1016/0003-4916(65)90280-0},
  urldate = {2026-11-10}
}

@article{hugenholtzGroundStateEnergyExcitation1959,
  title = {Ground-{{State Energy}} and {{Excitation Spectrum}} of a {{System}} of {{Interacting Bosons}}},
  author = {Hugenholtz, N. M. and Pines, D.},
  year = 1959,
  month = nov,
  journal = {Phys. Rev.},
  volume = {116},
  number = {3},
  pages = {489--506},
  issn = {0031-899X},
  doi = {10.1103/PhysRev.116.489},
  urldate = {2026-11-10},
  copyright = {http://link.aps.org/licenses/aps-default-license},
  langid = {english}
}

@article{igarashi1ExpansionThermodynamic1992,
  title = {1/{S} Expansion for Thermodynamic Quantities in a Two-Dimensional {{Heisenberg}} Antiferromagnet at Zero Temperature},
  author = {Igarashi, Jun-ichi},
  year = 1992,
  month = nov,
  journal = {Phys. Rev. B},
  volume = {46},
  number = {17},
  pages = {10763--10771},
  issn = {0163-1829, 1095-3795},
  doi = {10.1103/PhysRevB.46.10763},
  urldate = {2026-09-22},
  copyright = {http://link.aps.org/licenses/aps-default-license},
  langid = {english}
}

@article{liSelfconsistentRenormalizedSpinwave2026a,
  title = {Self-Consistent Renormalized Spin-Wave Theory of Magnetic and Topological Transitions in Two-Dimensional Honeycomb Ferromagnets},
  author = {Li, Jian-Lin and Wu, Chien-Te},
  year = 2026,
  month = feb,
  journal = {Phys. Rev. B},
  volume = {113},
  number = {7},
  pages = {075129},
  publisher = {American Physical Society},
  doi = {10.1103/4kpy-w9ng},
  urldate = {2026-10-19}
}

@article{merminAbsenceFerromagnetismAntiferromagnetism1966,
  title = {Absence of {{Ferromagnetism}} or {{Antiferromagnetism}} in {{One}}- or {{Two-Dimensional Isotropic Heisenberg Models}}},
  author = {Mermin, N. D. and Wagner, H.},
  year = 1966,
  month = nov,
  journal = {Phys. Rev. Lett.},
  volume = {17},
  number = {22},
  pages = {1133--1136},
  publisher = {American Physical Society},
  doi = {10.1103/PhysRevLett.17.1133},
  urldate = {2026-11-09}
}

@article{moriyaAnisotropicSuperexchangeInteraction1960,
  title = {Anisotropic {{Superexchange Interaction}} and {{Weak Ferromagnetism}}},
  author = {Moriya, T{\^o}ru},
  year = 1960,
  month = oct,
  journal = {Phys. Rev.},
  volume = {120},
  number = {1},
  pages = {91--98},
  publisher = {American Physical Society},
  doi = {10.1103/PhysRev.120.91},
  urldate = {2026-11-09}
}

@article{nambuQuasiParticlesGaugeInvariance1960,
  title = {Quasi-{{Particles}} and {{Gauge Invariance}} in the {{Theory}} of {{Superconductivity}}},
  author = {Nambu, Yoichiro},
  year = 1960,
  month = feb,
  journal = {Phys. Rev.},
  volume = {117},
  number = {3},
  pages = {648--663},
  publisher = {American Physical Society},
  doi = {10.1103/PhysRev.117.648},
  urldate = {2026-11-10}
}

@article{nikitinThermalEvolutionDirac2022,
  title = {Thermal {{Evolution}} of {{Dirac Magnons}} in the {{Honeycomb Ferromagnet}} {CrBr}$_3$},
  author = {Nikitin, S. E. and F{\aa}k, B. and Kr{\"a}mer, K. W. and Fennell, T. and Normand, B. and L{\"a}uchli, A. M. and R{\"u}egg, {\relax Ch}.},
  year = 2022,
  month = sep,
  journal = {Phys. Rev. Lett.},
  volume = {129},
  number = {12},
  pages = {127201},
  publisher = {American Physical Society},
  doi = {10.1103/PhysRevLett.129.127201},
  urldate = {2026-12-03}
}

@article{pershogubaDiracMagnonsHoneycomb2018,
  title = {Dirac {{Magnons}} in {{Honeycomb Ferromagnets}}},
  author = {Pershoguba, Sergey S. and Banerjee, Saikat and Lashley, J. C. and Park, Jihwey and {\AA}gren, Hans and Aeppli, Gabriel and Balatsky, Alexander V.},
  year = 2018,
  month = jan,
  journal = {Phys. Rev. X},
  volume = {8},
  number = {1},
  pages = {011010},
  issn = {2160-3308},
  doi = {10.1103/PhysRevX.8.011010},
  urldate = {2026-10-20},
  langid = {english}
}

@article{verbaHamiltonianFormalismNonlinear2019,
  title = {Hamiltonian Formalism for Nonlinear Spin Wave Dynamics under Antisymmetric Interactions: {{Application}} to {{Dzyaloshinskii-Moriya}} Interaction},
  shorttitle = {Hamiltonian Formalism for Nonlinear Spin Wave Dynamics under Antisymmetric Interactions},
  author = {Verba, Roman and Tiberkevich, Vasil and Slavin, Andrei},
  year = 2019,
  month = may,
  journal = {Phys. Rev. B},
  volume = {99},
  number = {17},
  pages = {174431},
  publisher = {American Physical Society},
  doi = {10.1103/PhysRevB.99.174431},
  urldate = {2026-11-10}
}

@article{wardIdentityQuantumElectrodynamics1950,
  title = {An {{Identity}} in {{Quantum Electrodynamics}}},
  author = {Ward, J. C.},
  year = 1950,
  month = apr,
  journal = {Phys. Rev.},
  volume = {78},
  number = {2},
  pages = {182--182},
  publisher = {American Physical Society},
  doi = {10.1103/PhysRev.78.182},
  urldate = {2026-11-10}
}

@article{wickEvaluationCollisionMatrix1950,
  title = {The {{Evaluation}} of the {{Collision Matrix}}},
  author = {Wick, G. C.},
  year = 1950,
  month = oct,
  journal = {Phys. Rev.},
  volume = {80},
  number = {2},
  pages = {268--272},
  issn = {0031-899X},
  doi = {10.1103/PhysRev.80.268},
  urldate = {2026-11-09},
  copyright = {http://link.aps.org/licenses/aps-default-license},
  langid = {english}
}

@article{zgidDynamicalMeanfieldTheory2011,
  title = {Dynamical Mean-Field Theory from a Quantum Chemical Perspective},
  author = {Zgid, Dominika and Chan, Garnet Kin-Lic},
  year = 2011,
  month = mar,
  journal = {J. Chem. Phys.},
  volume = {134},
  number = {9},
  pages = {094115},
  issn = {0021-9606},
  doi = {10.1063/1.3556707},
  urldate = {2026-11-09}
}

@article{zhuEfficientFormulationInitio2020,
  title = {Efficient {{Formulation}} of {{Ab Initio Quantum Embedding}} in {{Periodic Systems}}: {{Dynamical Mean-Field Theory}}},
  shorttitle = {Efficient {{Formulation}} of {{Ab Initio Quantum Embedding}} in {{Periodic Systems}}},
  author = {Zhu, Tianyu and Cui, Zhi-Hao and Chan, Garnet Kin-Lic},
  year = 2020,
  month = jan,
  journal = {J. Chem. Theory Comput.},
  volume = {16},
  number = {1},
  pages = {141--153},
  issn = {1549-9618},
  doi = {10.1021/acs.jctc.9b00934},
  urldate = {2026-11-09}
}

@article{zhuTopologicalMagnonInsulators2021,
  title = {Topological Magnon Insulators in Two-Dimensional van Der {{Waals}} Ferromagnets {{CrSiTe$_3$}} and {{CrGeTe$_3$}}: {{Toward}} Intrinsic Gap-Tunability},
  shorttitle = {Topological Magnon Insulators in Two-Dimensional van Der {{Waals}} Ferromagnets {{CrSiTe3}} and {{CrGeTe3}}},
  author = {Zhu, Fengfeng and Zhang, Lichuan and Wang, Xiao and {dos Santos}, Flaviano Jos{\'e} and Song, Junda and Mueller, Thomas and Schmalzl, Karin and Schmidt, Wolfgang F. and Ivanov, Alexandre and Park, Jitae T. and Xu, Jianhui and Ma, Jie and Lounis, Samir and Bl{\"u}gel, Stefan and Mokrousov, Yuriy and Su, Yixi and Br{\"u}ckel, Thomas},
  year = 2021,
  month = sep,
  journal = {Science Advances},
  volume = {7},
  number = {37},
  pages = {eabi7532},
  publisher = {American Association for the Advancement of Science},
  doi = {10.1126/sciadv.abi7532},
  urldate = {2026-11-09}
}

@article{jasrasariaStrongAnharmonicityDictates2025,
  title = {Strong Anharmonicity Dictates Ultralow Thermal Conductivities of Type-{{I}} Clathrates},
  author = {Jasrasaria, Dipti and Berkelbach, Timothy C.},
  year = 2025,
  month = jul,
  journal = {Phys. Rev. B},
  volume = {112},
  number = {1},
  pages = {014308},
  publisher = {American Physical Society},
  doi = {10.1103/s9z1-htzl},
  urldate = {2026-12-01}
}

@article{liebschTemperatureBathSize2011,
  title = {Temperature and Bath Size in Exact Diagonalization Dynamical Mean Field Theory},
  author = {Liebsch, Ansgar and Ishida, Hiroshi},
  year = 2011,
  month = dec,
  journal = {J. Phys.: Condens. Matter},
  volume = {24},
  number = {5},
  pages = {053201},
  publisher = {IOP Publishing},
  issn = {0953-8984},
  doi = {10.1088/0953-8984/24/5/053201},
  urldate = {2026-12-01},
  langid = {english}
}

@article{shihAnharmonicLatticeDynamics2022,
  title = {Anharmonic Lattice Dynamics from Vibrational Dynamical Mean-Field Theory},
  author = {Shih, Petra and Berkelbach, Timothy C.},
  year = 2022,
  month = oct,
  journal = {Phys. Rev. B},
  volume = {106},
  number = {14},
  pages = {144307},
  publisher = {American Physical Society},
  doi = {10.1103/PhysRevB.106.144307},
  urldate = {2026-12-01}
}

@article{barman2021MagnonicsRoadmap2021,
  title = {The 2021 {{Magnonics Roadmap}}},
  author = {Barman, Anjan and Gubbiotti, Gianluca and Ladak, S and Adeyeye, A O and Krawczyk, M and Gr{\"a}fe, J and Adelmann, C and Cotofana, S and Naeemi, A and Vasyuchka, V I and Hillebrands, B and Nikitov, S A and Yu, H and Grundler, D and Sadovnikov, A V and Grachev, A A and Sheshukova, S E and Duquesne, J-Y and Marangolo, M and Csaba, G and Porod, W and Demidov, V E and Urazhdin, S and Demokritov, S O and Albisetti, E and Petti, D and Bertacco, R and Schultheiss, H and Kruglyak, V V and Poimanov, V D and Sahoo, S and Sinha, J and Yang, H and M{\"u}nzenberg, M and Moriyama, T and Mizukami, S and Landeros, P and Gallardo, R A and Carlotti, G and Kim, J-V and Stamps, R L and Camley, R E and Rana, B and Otani, Y and Yu, W and Yu, T and Bauer, G E W and Back, C and Uhrig, G S and Dobrovolskiy, O V and Budinska, B and Qin, H and {van Dijken}, S and Chumak, A V and Khitun, A and Nikonov, D E and Young, I A and Zingsem, B W and Winklhofer, M},
  year = 2021,
  month = aug,
  journal = {J. Phys.: Condens. Matter},
  volume = {33},
  number = {41},
  pages = {413001},
  publisher = {IOP Publishing},
  issn = {0953-8984},
  doi = {10.1088/1361-648X/abec1a},
  urldate = {2026-12-02},
  langid = {english}
}

@article{kiemCrucialRoleMagnetic2026,
  title = {Crucial {{Role}} of {{Magnetic Dipole}} and {{Anomalous Field Dependence}} in {{NiPS$_3$}}},
  author = {Kiem, Do Hoon and Nauman, Muhammad and Choi, Joonyoung and Graf, David and Kim, Junghyun and Yang, Heejun and Park, Je-Geun and Jo, Younjung and Han, Myung Joon},
  year = 2026,
  journal = {Small},
  volume = {22},
  number = {62},
  pages = {e75903},
  issn = {1613-6829},
  doi = {10.1002/smll.75903},
  urldate = {2026-12-02},
  copyright = {\copyright{} 2026 The Author(s). Small published by Wiley-VCH GmbH},
  langid = {english}
}

@article{solovyevLongrangeMagneticInteraction2026,
  title = {Long-Range Magnetic Interaction within Quantum Electrodynamics Formalism},
  author = {Solovyev, D. and Zalialiutdinov, T. and Anikin, A. and Bobylev, A. and Kvasov, P. and {Lopez-Rodriguez}, J. J. and Moshkin, A. and Zinenko, D. and Glazov, D.},
  year = 2026,
  month = sep,
  journal = {Phys. Rev. A},
  volume = {114},
  number = {3},
  pages = {032812},
  publisher = {American Physical Society},
  doi = {10.1103/b99m-q1w7},
  urldate = {2026-12-02}
}

@article{wangMagneticDipoledipoleInteraction2018,
  title = {Magnetic Dipole-Dipole Interaction Induced by the Electromagnetic Field},
  author = {Wang, Jiaxuan and Dong, Hui and Li, Sheng-Wen},
  year = 2018,
  month = jan,
  journal = {Phys. Rev. A},
  volume = {97},
  number = {1},
  pages = {013819},
  publisher = {American Physical Society},
  doi = {10.1103/PhysRevA.97.013819},
  urldate = {2026-12-02}
}

@article{leeSpinorbitCouplingControlled2026a,
  title = {Spin-Orbit Coupling Controlled Two-Dimensional Magnetism in Chromium Trihalides},
  author = {Lee, Inhee and Cen, Jiefu and Molchanov, Oleksandr and Feng, Shi and Huey, Warren L. and Van Tol, Johan and Goldberger, Joshua E. and Trivedi, Nandini and Kee, Hae-Young and Hammel, P. Chris},
  year = 2026,
  month = jan,
  journal = {Phys. Rev. B},
  volume = {113},
  number = {1},
  pages = {014401},
  issn = {2469-9950, 2469-9969},
  doi = {10.1103/qg64-ztxj},
  urldate = {2026-11-10},
  langid = {english}
}

@article{camleyConsequencesDzyaloshinskiiMoriyaInteraction2023,
  title = {Consequences of the {{Dzyaloshinskii-Moriya}} Interaction},
  author = {Camley, Robert E. and Livesey, Karen L.},
  year = 2023,
  month = aug,
  journal = {Surf. Sci. Rep.},
  volume = {78},
  number = {3},
  pages = {100605},
  issn = {0167-5729},
  doi = {10.1016/j.surfrep.2023.100605},
  urldate = {2026-12-02}
}

@article{koretsuneFirstPrinciplesEvaluationDzyaloshinskii2018,
  title = {First-{{Principles Evaluation}} of the {{Dzyaloshinskii}}--{{Moriya Interaction}}},
  author = {Koretsune, Takashi and Kikuchi, Toru and Arita, Ryotaro},
  year = 2018,
  month = apr,
  journal = {J. Phys. Soc. Jpn.},
  volume = {87},
  number = {4},
  pages = {041011},
  publisher = {The Physical Society of Japan},
  issn = {0031-9015},
  doi = {10.7566/JPSJ.87.041011},
  urldate = {2026-12-02}
}

@article{kuepferlingMeasuringInterfacialDzyaloshinskiiMoriya2023,
  title = {Measuring Interfacial {{Dzyaloshinskii-Moriya}} Interaction in Ultrathin Magnetic Films},
  author = {Kuepferling, M. and Casiraghi, A. and Soares, G. and Durin, G. and {Garcia-Sanchez}, F. and Chen, L. and Back, C. H. and Marrows, C. H. and Tacchi, S. and Carlotti, G.},
  year = 2023,
  month = mar,
  journal = {Rev. Mod. Phys.},
  volume = {95},
  number = {1},
  pages = {015003},
  publisher = {American Physical Society},
  doi = {10.1103/RevModPhys.95.015003},
  urldate = {2026-12-02}
}

@article{kuboFluctuationdissipationTheorem1966,
  title = {The Fluctuation-Dissipation Theorem},
  author = {Kubo, R.},
  year = 1966,
  month = jan,
  journal = {Rep. Prog. Phys.},
  volume = {29},
  number = {1},
  pages = {255},
  issn = {0034-4885},
  doi = {10.1088/0034-4885/29/1/306},
  urldate = {2026-12-02},
  langid = {english}
}

@article{vanhoveTimeDependentCorrelationsSpins1954,
  title = {Time-{{Dependent Correlations}} between {{Spins}} and {{Neutron Scattering}} in {{Ferromagnetic Crystals}}},
  author = {Van Hove, L{\'e}on},
  year = 1954,
  month = sep,
  journal = {Phys. Rev.},
  volume = {95},
  number = {6},
  pages = {1374--1384},
  publisher = {American Physical Society},
  doi = {10.1103/PhysRev.95.1374},
  urldate = {2026-12-02}
}

@article{bayrakciLifetimesAntiferromagneticMagnons2013,
  title = {Lifetimes of {{Antiferromagnetic Magnons}} in {{Two}} and {{Three Dimensions}}: {{Experiment}}, {{Theory}}, and {{Numerics}}},
  shorttitle = {Lifetimes of {{Antiferromagnetic Magnons}} in {{Two}} and {{Three Dimensions}}},
  author = {Bayrakci, S. P. and Tennant, D. A. and Leininger, {\relax Ph}. and Keller, T. and Gibson, M. C. R. and Wilson, S. D. and Birgeneau, R. J. and Keimer, B.},
  year = 2013,
  month = jul,
  journal = {Phys. Rev. Lett.},
  volume = {111},
  number = {1},
  pages = {017204},
  publisher = {American Physical Society},
  doi = {10.1103/PhysRevLett.111.017204},
  urldate = {2026-12-03}
}

@article{lothMeasurementFastElectron2010,
  title = {Measurement of {{Fast Electron Spin Relaxation Times}} with {{Atomic Resolution}}},
  author = {Loth, Sebastian and Etzkorn, Markus and Lutz, Christopher P. and Eigler, D. M. and Heinrich, Andreas J.},
  year = 2010,
  month = sep,
  journal = {Science},
  volume = {329},
  number = {5999},
  pages = {1628--1630},
  publisher = {American Association for the Advancement of Science},
  doi = {10.1126/science.1191688},
  urldate = {2026-12-02}
}

@article{maMagnetoelasticCouplingStrongly2025,
  title = {Magnetoelastic Coupling in Strongly Correlated Electron Systems Studied by Inelastic Neutron Scattering: A Review},
  shorttitle = {Magnetoelastic Coupling in Strongly Correlated Electron Systems Studied by Inelastic Neutron Scattering},
  author = {Ma, Ziru and Lv, Baijiang and Li, Xin and Liu, Benqiong},
  year = 2025,
  month = nov,
  journal = {J. Phys.: Condens. Matter},
  volume = {37},
  number = {46},
  pages = {463001},
  issn = {0953-8984, 1361-648X},
  doi = {10.1088/1361-648X/ae1778},
  urldate = {2026-12-02}
}

@misc{ainsworthAnalyticalTheoryHigherOrder2026,
  title = {Analytical {{Theory}} of {{Higher-Order Collective Spin Interactions}} in {{Cavity Quantum Electrodynamics}}},
  author = {Ainsworth, Leilani and Gomes, Chase and Prescott, Joseph and Wilcox, Kaley and Sullivan, Jack and Teran, Esteban and Bilakhia, Manav and Colombo, Simone},
  year = 2026,
  month = aug,
  number = {arXiv:2608.14343},
  eprint = {2608.14343},
  publisher = {arXiv},
  doi = {10.48550/arXiv.2608.14343},
  urldate = {2026-12-03},
  archiveprefix = {arXiv}
}

@article{kitagawaSqueezedSpinStates1993,
  title = {Squeezed Spin States},
  author = {Kitagawa, Masahiro and Ueda, Masahito},
  year = 1993,
  month = jun,
  journal = {Phys. Rev. A},
  volume = {47},
  number = {6},
  pages = {5138--5143},
  publisher = {American Physical Society},
  doi = {10.1103/PhysRevA.47.5138},
  urldate = {2026-12-03}
}

@article{liCollectiveSpinLightLightMediated2022,
  title = {Collective {{Spin-Light}} and {{Light-Mediated Spin-Spin Interactions}} in an {{Optical Cavity}}},
  author = {Li, Zeyang and Braverman, Boris and Colombo, Simone and Shu, Chi and Kawasaki, Akio and Adiyatullin, Albert F. and {Pedrozo-Pe{\~n}afiel}, Edwin and Mendez, Enrique and Vuleti{\'c}, Vladan},
  year = 2022,
  month = apr,
  journal = {PRX Quantum},
  volume = {3},
  number = {2},
  pages = {020308},
  publisher = {American Physical Society},
  doi = {10.1103/PRXQuantum.3.020308},
  urldate = {2026-12-03}
}

@article{liuSpinorbitCouplingLinear2020,
  title = {Spin-Orbit Coupling and Linear Crossings of Dipolar Magnons in van Der {{Waals}} Antiferromagnets},
  author = {Liu, Jie and Wang, Lin and Shen, Ka},
  year = 2020,
  month = oct,
  journal = {Phys. Rev. B},
  volume = {102},
  number = {14},
  pages = {144416},
  publisher = {American Physical Society},
  doi = {10.1103/PhysRevB.102.144416},
  urldate = {2026-12-03}
}

@article{soumyanarayananEmergentPhenomenaInduced2016,
  title = {Emergent Phenomena Induced by Spin--Orbit Coupling at Surfaces and Interfaces},
  author = {Soumyanarayanan, Anjan and Reyren, Nicolas and Fert, Albert and Panagopoulos, Christos},
  year = 2016,
  month = nov,
  journal = {Nature},
  volume = {539},
  number = {7630},
  pages = {509--517},
  publisher = {Nature Publishing Group},
  issn = {1476-4687},
  doi = {10.1038/nature19820},
  urldate = {2026-12-03},
  copyright = {2016 Macmillan Publishers Limited, part of Springer Nature. All rights reserved.},
  langid = {english}
}

@article{yanTwistedSurfaceMagnons2025,
  title = {Twisted Surface Magnons Induced by Magnon Spin-Orbit Coupling},
  author = {Yan, Zhi-Ming and Li, Zhi-Xiong and Wang, Xi-Guang and Han, Xiufeng and Guo, Guang-Hua},
  year = 2025,
  month = sep,
  journal = {Phys. Rev. B},
  volume = {112},
  number = {9},
  pages = {094441},
  publisher = {American Physical Society},
  doi = {10.1103/dyd7-vp2j},
  urldate = {2026-12-03}
}

@article{zakeriMagnonLifetimesFe1102012,
  title = {Magnon {{Lifetimes}} on the {{Fe}}(110) {{Surface}}: {{The Role}} of {{Spin-Orbit Coupling}}},
  shorttitle = {Magnon {{Lifetimes}} on the {{Fe}}(110) {{Surface}}},
  author = {Zakeri, {\relax Kh}. and Zhang, Y. and Chuang, T.-H. and Kirschner, J.},
  year = 2012,
  month = may,
  journal = {Phys. Rev. Lett.},
  volume = {108},
  number = {19},
  pages = {197205},
  publisher = {American Physical Society},
  doi = {10.1103/PhysRevLett.108.197205},
  urldate = {2026-12-03}
}

@Article{Kundu2023,
  title = {{{PathSum}}: {{A C}}++ and {{Fortran}} Suite of Fully Quantum Mechanical Real-Time Path Integral Methods for (Multi-)System + Bath Dynamics},
  shorttitle = {{{PathSum}}},
  author = {Kundu, Sohang and Makri, Nancy},
  year = 2023,
  month = jun,
  journal = {J. Chem. Phys.},
  volume = {158},
  number = {22},
  pages = {224801},
  issn = {0021-9606},
  doi = {10.1063/5.0151748},
  urldate = {2026-12-03}
}

@unpublished{kundu2026aivdmft,
  author = {Kundu, Sohang and Timothy C. Berkelbach},
  title  = {Ab Initio Vibrational Dynamical Mean Field Theory},
  note   = {In preparation},
  year   = {2026}
}

@Article{Bai2023,
  title = {Instabilities of Heavy Magnons in an Anisotropic Magnet},
  author = {Bai, Xiaojian and Zhang, Shang-Shun and Zhang, Hao and Dun, Zhiling and Phelan, W. Adam and Garlea, V. Ovidiu and Mourigal, Martin and Batista, Cristian D.},
  year = 2023,
  month = jul,
  journal = {Nature Communications},
  volume = {14},
  number = {1},
  pages = {4199},
  publisher = {Nature Publishing Group},
  issn = {2041-1723},
  doi = {10.1038/s41467-023-39940-1},
  urldate = {2026-12-03},
  copyright = {2023 The Author(s)},
  langid = {english}
}

@article{bozhkoMagnonphononInteractionsMagnon2020,
  title = {Magnon-Phonon Interactions in Magnon Spintronics ({{Review}} Article)},
  author = {Bozhko, D. A. and Vasyuchka, V. I. and Chumak, A. V. and Serga, A. A.},
  year = 2020,
  month = apr,
  journal = {Low Temp. Phys.},
  volume = {46},
  number = {4},
  pages = {383--399},
  issn = {1063-777X},
  doi = {10.1063/10.0000872},
  urldate = {2026-12-03}
}

@article{liAdvancesCoherentCoupling2021,
  title = {Advances in Coherent Coupling between Magnons and Acoustic Phonons},
  author = {Li, Yi and Zhao, Chenbo and Zhang, Wei and Hoffmann, Axel and Novosad, Valentyn},
  year = 2021,
  month = jun,
  journal = {APL Mater.},
  volume = {9},
  number = {6},
  pages = {060902},
  issn = {2166-532X},
  doi = {10.1063/5.0047054},
  urldate = {2026-12-03}
}

@article{wangMagnonPhononCoupling2023,
  title = {Magnon--Phonon Coupling: From Fundamental Physics to Applications},
  shorttitle = {Magnon--Phonon Coupling},
  author = {Wang, Ke and Ren, Kai and Hou, Yinlong and Cheng, Yuan and Zhang, Gang},
  year = 2023,
  month = sep,
  journal = {Phys. Chem. Chem. Phys.},
  volume = {25},
  number = {33},
  pages = {21802--21815},
  issn = {1463-9076},
  doi = {10.1039/d3cp02683c},
  urldate = {2026-12-03}
}

@article{luTopologicalPhaseTransitions2021a,
  title = {Topological {{Phase Transitions}} of {{Dirac Magnons}} in {{Honeycomb Ferromagnets}}},
  author = {Lu, Yu-Shan and Li, Jian-Lin and Wu, Chien-Te},
  year = 2021,
  month = nov,
  journal = {Phys. Rev. Lett.},
  volume = {127},
  number = {21},
  pages = {217202},
  issn = {0031-9007, 1079-7114},
  doi = {10.1103/PhysRevLett.127.217202},
  urldate = {2026-12-03},
  langid = {english}
}

@article{bieniekDynamicalMeanfieldTheory2026,
  title = {Dynamical Mean-Field Theory for Dense Spin Systems at Finite Temperature},
  author = {Bieniek, Przemys{\l}aw and Gr{\"a}{\ss}er, Timo and Uhrig, G{\"o}tz S.},
  year = 2026,
  month = oct,
  journal = {SciPost Physics Core},
  volume = {9},
  number = {4},
  pages = {068},
  issn = {2666-9366},
  doi = {10.21468/SciPostPhysCore.9.4.068},
  urldate = {2026-12-03},
  langid = {english}
}

\end{document}